%% file: uqpe_paper.tex
\documentclass[11pt]{article}
\usepackage[margin=1in]{geometry}
\usepackage{amsmath,amssymb,amsthm,bm}
\usepackage{booktabs,array,float,graphicx}
\usepackage{placeins}
\usepackage[authoryear,round]{natbib}
\usepackage[colorlinks=true,linkcolor=blue!50!black,citecolor=blue!50!black,urlcolor=blue!50!black]{hyperref}
\usepackage{xcolor}
\usepackage{enumitem}
\usepackage{setspace}
\usepackage{tabularx}
\usepackage{todonotes}
\newtheorem{theorem}{Theorem}[section]
\newtheorem{proposition}{Proposition}[section]
\newtheorem{lemma}{Lemma}[section]
\newtheorem{corollary}{Corollary}[section]
\theoremstyle{definition}
\newtheorem{assumption}{Assumption}[section]
\newtheorem{remark}{Remark}[section]
\newtheorem{example}{Example}[section]
\numberwithin{equation}{section}
\numberwithin{table}{section}
\numberwithin{figure}{section}

\newcommand{\E}{\mathbb{E}}
\newcommand{\Var}{\operatorname{Var}}

\newcommand{\1}{\mathbf{1}}
\newcommand{\Pn}{\mathbb{P}_n}
\newcommand{\U}{\mathcal{U}}
\newcommand{\X}{\mathcal{X}}
\newcommand{\uqpe}{\mathrm{UQPE}}

\newcommand{\tri}{\hfill$\blacktriangle$}

\newif\ifUQPEred

\allowdisplaybreaks

\title{Root-$n$ Asymptotically Normal Estimation \\ of Unconditional Quantile Partial Effects\thanks{We thank Juan Carlos Escanciano and David Jacho-Chavez for very useful suggestions.}}
\author{
Ryutah Kato\thanks{Ryutah Kato. Associate Professor of Economics, Yokohama National University.} 
\and 
Yuya Sasaki\thanks{Yuya Sasaki. Brian and Charlotte Grove Chair and Professor of Economics. Vanderbilt University.}}
\date{}

\begin{document}





\maketitle

\begin{abstract}
\noindent 
The state-of-the-art quantile-regression approach to estimating the unconditional quantile partial effect (UQPE) converges at the nonparametric $\sqrt{nh}$ rate. We show that, within the same quantile regression framework and under suitable regularity conditions, the UQPE can be estimated at the parametric $\sqrt{n}$ rate. While the existing estimator relies on local information from observed outcomes, our approach exploits global information by integrating over the conditional quantile index, without changing the estimand or the underlying model. We derive the influence function, establish $\sqrt{n}$ asymptotic normality, and provide plug-in standard errors. We also establish weak convergence over quantile indices and
justify simultaneous confidence bands using a Gaussian
multiplier procedure.
Monte Carlo simulations corroborate the asymptotic theory, and an application to the Current Population Survey demonstrates
sizable gains in precision.

\medskip\noindent\textbf{Keywords:} unconditional quantile regression, quantile regression, $\sqrt n$ asymptotic normality.\\
\textbf{JEL:} C14, C21.
\end{abstract}

\section{Introduction}

Unconditional quantile regression, introduced by \citet*{FFL2009}, has become a standard tool for analyzing how a marginal change in a covariate shifts the quantiles of the unconditional distribution of an outcome. Its main parameter, the unconditional quantile partial effect (UQPE), answers questions about the population as a whole, such as how the lower tail of the wage distribution would respond if every worker had one more year of experience. Notable applications include the decomposition of changes in wage distributions \citep*{FLF2011,FFL2018}, the motherhood wage penalty across the wage distribution \citep*{KB2014}, and health outcomes such as medication adherence \citep*{BB2013}, among numerous others.

A distinctive feature of the UQPE is that it involves the density of the outcome at a quantile. Without further restrictions, it is not pathwise differentiable, and the available estimators converge at a nonparametric rate $\sqrt{nh}$, where $h$ is a bandwidth. These estimators include the recentered influence function (RIF) regressions of \citet*{FFL2009}, the debiased machine-learning estimator of \citet*{SUZ2022}, and the conditional-quantile-based estimator of \citet*{AGMM2024}. 

Our work builds on these contributions, and in particular on \citet*{AGMM2024}. They show that, under the quantile regression (QR) model $Q_Y(u\mid x)=p(x)'\beta(u)$, the UQPE is a weighted average of conditional quantile partial effects (CQPEs) evaluated at covariate-specific quantile levels. This representation links conditional and unconditional quantile regression, and it allows the UQPE to be estimated from the QR coefficients that applied researchers routinely compute, without specifying a regression model for the RIF. Their estimator is a kernel regression of the matched CQPEs on the outcome and converges at the nonparametric rate $\sqrt{nh}$. Focusing on the same model, we ask how fast the UQPE can be estimated within this framework. We find that it is $\sqrt n$-estimable. The key observation is that the QR model specifies the entire conditional distribution of the outcome. For every individual in the sample, one can, therefore, compute from the model the conditional density of his or her outcome evaluated at the unconditional quantile, and average the CQPEs of all individuals with these densities as weights. There is no need to restrict attention to the individuals whose observed outcomes happen to lie close to the quantile of interest. The resulting estimator integrates over the quantile index and uses all observations. This estimator is $\sqrt n$-consistent and asymptotically normal.

The techniques underlying our asymptotic theory are closely related to prior research on $\sqrt n$-consistent estimation of densities of functions of several observations. Our approach draws parallels with the convolution estimators of the response density in regression models by \citet{Frees1994}, \citet{EJ2012} and \citet{SW2013}, the local U-statistic processes of \citet{GM2007}, and dyadic density estimation by \citet*{GNP2024}. In all of these, variation from the other side of each pair is what yields the parametric rate. In our setting one side of the pair is the observed covariate and the other is the quantile index, whose distribution is known (to be uniform), so that the average over the index is a computation rather than a sample average. The estimation error of the QR process enters through a V-statistic in the observations, whose projection gives an $O_p(n^{-1/2})$ term.

The mechanism underlying our attainment of the $\sqrt{n}$ rate differs from those in several seemingly related papers. \citet*{CFM2013} consider the effects of \textit{finite} counterfactual changes, which are amenable to $\sqrt{n}$-estimation, as opposed to \textit{infinitesimal} effects as is the case for the UQPE, whose estimation generally entails nonparametric $\sqrt{nh}$ convergence rates. \citet*{ZJL2024} achieve the parametric $\sqrt{n}$ rate by considering an alternative estimand that averages partial effects over quantile intervals. In contrast, we continue to focus on the original UQPE as the estimand and work within the QR framework of \citet*{AGMM2024}, whose estimator converges at a nonparametric $\sqrt{nh}$ rate.

Table~\ref{tab:comparison} summarizes alternative methods for estimating the UQPE in the literature. While these methods differ in their underlying regression specifications and estimation strategies, they generally entail nonparametric convergence rates. Our proposed estimator attains the parametric rate without altering the estimand (UQPE) or imposing a separate parametric specification (QR).

\begin{table}[!tb]
\centering
\footnotesize
\setlength{\tabcolsep}{4pt}
\renewcommand{\arraystretch}{1.3}
\caption{Comparison of Alternative Estimation Methods for the UQPE}
\label{tab:comparison}
\begin{tabularx}{\textwidth}{
    @{}lcl
    >{\raggedright\arraybackslash}X
    >{\raggedright\arraybackslash}X
    c@{}}
\toprule
Paper & Estimand & Method & Restriction/Specification & Estimator & Rate \\
\midrule

\citet{FFL2009}
& UQPE & RIF & Linear conditional RIF mean & RIF-OLS & $\sqrt{nh}$ \\

\citet{FFL2009}
& UQPE & RIF & Logit conditional probability & RIF-Logit & $\sqrt{nh}$ \\

\citet{FFL2009}
& UQPE & RIF & No fixed functional form & RIF-NP & $\sqrt{nh}$ \\

\citet{SUZ2022}
& UQPE & RIF & Approximately sparse functions & Debiased machine learning & $\sqrt{nh}$ \\

\citet{AGMM2024}
& UQPE & QR & Linear QR & \eqref{eq:nw} & $\sqrt{nh}$ \\

\bf---This paper---
& UQPE & QR & Linear QR & \eqref{eq:cf} and \eqref{eq:est} & $\bm{\sqrt{n}}$ \\

\bottomrule
\end{tabularx}

\par\smallskip
\begin{minipage}{\textwidth}
\footnotesize
Note: RIF stands for recentered influence function,
and QR stands for quantile regression.
The convergence rates are generic rates under the
respective regularity conditions, where $h$ denotes
a kernel bandwidth. For the RIF-based estimators,
the nonparametric rate arises from estimation of the
unconditional outcome density.
\end{minipage}
\end{table}

Our $\sqrt{n}$ results bear on the comparison with the existing $\sqrt{nh}$-estimator. In a design calibrated to the Current Population Survey (CPS), our proposed estimator reduces the mean squared error by 22--60\% relative to the kernel-regression estimator. In the CPS data application, its standard errors are 15--26\% smaller than the bootstrap standard errors of the existing estimator

\paragraph{Organization.}
The rest of the paper is organized as follows. Section~\ref{sec:setup} introduces the setup and the estimator. Section~\ref{sec:theory} develops the asymptotic theory. Section~\ref{sec:mc} presents simulation results, and Section~\ref{sec:app} provides an empirical application to the CPS. Section~\ref{sec:concl} concludes. All mathematical proofs and additional details are collected in the appendix.

\section{The Setup and Estimation Method}\label{sec:setup}

In this section, we introduce the QR framework and establish a representation of the UQPE that motivates our proposed estimator. We then present the estimation procedure, discuss its distinction from the existing QR-based estimator, and provide an algorithm for practical implementation.

\subsection{The Setup}\label{sec:model}
Let $\{(Y_i,X_i): i=1,\dots,n$\} be i.i.d.\ copies of $(Y,X)$, where $Y$ is scalar and $X=(X_1,X_{-1})$ with $X_1$ continuously distributed. Let $p(x)\in\mathbb R^d$ be a vector of known transformations of $x$ (e.g.\ $1$, $x_1$, $x_1^2$, $x_{-1}$, and interactions), $P\equiv p(X)$, and $c(x)\equiv\partial p(x)/\partial x_1$. Following \citet{AGMM2024}, the maintained model is QR on a compact set of quantile indices $\U=[u_\ell,u_h]\subset(0,1)$:
\begin{equation}\label{eq:lqr}
Q_Y(u\mid x)=p(x)'\beta(u)
\qquad\text{for } u\in\U \text{ and } x\in\X.
\end{equation}
Equivalently, $Y=p(X)'\beta(U)$ on the event $U\in\U$, where $U\sim\mathrm{U}(0,1)$ is independent of $X$ by the Skorohod representation. Write $f(t\mid x)$ for the conditional density of $Y$ given $X=x$, and $\xi_t(x)\equiv F_{Y|X}(t\mid x)$ for the conditional quantile level of $Y=t$ given $X=x$. Under \eqref{eq:lqr}, $p(x)'\beta(\xi_t(x))=t$ and $f(t\mid x)=1/\{p(x)'\dot\beta(\xi_t(x))\}$, where $\dot\beta$ denotes the derivative of $\beta$. Fix $\tau\in(0,1)$, let $q=q_\tau$ be the unconditional $\tau$-quantile of $Y$, write $\xi(x)\equiv\xi_q(x)$ for short, and let
\[
m(x)\equiv c(x)'\beta(\xi(x))=\partial_{x_1}Q_Y(u\mid x)\big|_{u=\xi(x)}
\]
be the CQPE at the conditional quantile corresponding to $q$ \citep{FFL2009,AGMM2024}.

\citet{FFL2009} define the UQPE as the effect of a marginal location shift $X_1\mapsto X_1+\delta$ on $q_\tau$, and establish that $\uqpe(\tau)=-\E[\partial_{x_1}F_{Y|X}(q\mid X)]/f_Y(q)$. Under \eqref{eq:lqr} \textit{\`a la} \citet{AGMM2024},  this parameter further admits the following representations.

\begin{lemma}[Identification]\label{lem:id}
Suppose that \eqref{eq:lqr} holds, $\beta$ is continuously differentiable on $\U$ with $\inf_{u,x}p(x)'\dot\beta(u)>0$, $P$ has compact support, $c$ is bounded on the support of $X$, $\xi(x)\in\mathrm{int}\,\U$ for all $x\in\X$, and $f_Y(q)>0$. Then,
\begin{equation}\label{eq:id}
\theta\equiv\uqpe(\tau)=\frac{\E[f(q\mid X)\,m(X)]}{\E[f(q\mid X)]}=\E\big[c(X)'\beta(U)\mid P'\beta(U)=q\big],
\end{equation}
where the expectation is taken under the distribution
of $U\sim\mathrm{U}(0,1)$ conditional on $U\in\U$,
with $U$ independent of $X$.
\end{lemma}

The first equality in \eqref{eq:id} is familiar from \citet{FFL2009} and \citet{AGMM2024}. It expresses $\theta$ as a weighted average of the matched CQPEs, with weights proportional to $f(q\mid X)$. The second equality, which we build on, rests on the fact that both $f(q\mid x)$ and $f(q\mid x)m(x)$
can be written as integrals over the quantile index. Since $u\mapsto p(x)'\beta(u)$ is strictly increasing, the change of variables $t=p(x)'\beta(u)$ gives
\begin{equation}\label{eq:delta}
f(q\mid x)=\int_\U\delta\big(q-p(x)'\beta(u)\big)\,du
\quad\text{and}\quad
f(q\mid x)\,m(x)=\int_\U\delta\big(q-p(x)'\beta(u)\big)\,c(x)'\beta(u)\,du,
\end{equation}
where $\delta$ denotes the Dirac delta. Heuristically, the last expression in \eqref{eq:id} reads as follows. Draw an individual $X$ from the population and, independently, a quantile level $U$ from the uniform distribution. The pair generates the outcome $P'\beta(U)$, and $\theta$ is the average CQPE $c(X)'\beta(U)$ among the pairs whose generated outcome equals $q$. Because the distribution of $U$ is known (to be uniform), conditioning on this event does not require any observed outcome to lie near $q$.

\subsection{Estimation}\label{sec:est}
The integrals in \eqref{eq:delta} suggest replacing the Dirac delta by a kernel and replacing the population quantities by estimates. Let $K$ be a kernel, $K_h(\cdot)\equiv K(\cdot/h)/h$ where $h$ denotes a bandwidth, and let $u_1<\dots<u_M$ be an equally spaced grid with mesh $\Delta u$ covering $\U$.

Our main estimator is cross-fitted. Split the sample index set $\{1,\dots,n\}$ into a fixed number $L$ of folds $I_1,\dots,I_L$ of equal size, and let $\ell(i)$ denote the fold that contains observation $i$. For each fold $\ell$, compute the QR process $\{\hat\beta_{-\ell}(u_k)$: $k=1,\dots,M\}$ and the sample $\tau$-quantile $\hat q_{-\ell}$ from the observations outside $I_\ell$. For each observation $i$ and grid point $k$, let
\[
\hat w_{ik}\equiv K_h\big(\hat q_{-\ell(i)}-P_i'\hat\beta_{-\ell(i)}(u_k)\big)
\qquad\text{and}\qquad
\hat C_{ik}\equiv c(X_i)'\hat\beta_{-\ell(i)}(u_k)
\]
be the cross-fitted weight and CQPE estimator, respectively. If the bandwidth $h$ is chosen from the data, it is computed from the observations outside $I_{\ell(i)}$ as well (cf. the Algorithm below), so that the estimated first-step quantities entering the weights of observation $i$ are independent of
observation $i$. The cross-fitted estimator is
\begin{equation}\label{eq:cf}
\hat\theta_{CF}\equiv\frac{\sum_{i=1}^n\sum_{k=1}^M\hat w_{ik}\,\hat C_{ik}}{\sum_{i=1}^n\sum_{k=1}^M\hat w_{ik}}.
\end{equation}
By \eqref{eq:delta}, $\Delta u\sum_k\hat w_{ik}$ approximates $f(q\mid X_i)$, the density with which the outcome of individual $i$ equals $q$, and $\sum_k\hat w_{ik}\hat C_{ik}/\sum_k\hat w_{ik}$ approximates the matched CQPE $m(X_i)$. The estimator \eqref{eq:cf} is, thus, the sample analogue of the expression in \eqref{eq:id}. 

At the expense of an additional stochastic equicontinuity assumption, we may also consider the full-sample estimator $\hat\theta$, which is defined in the same way, with the first step $(\hat\beta,\hat q)$ computed from all observations in place of $(\hat\beta_{-\ell(i)},\hat q_{-\ell(i)})$. With $\hat w_{ik}$ and $\hat C_{ik}$ redefined accordingly, we write
\begin{equation}\label{eq:est}
\hat\theta\equiv\frac{\hat N}{\hat D},\qquad\text{where}\qquad
\hat N\equiv\frac{\Delta u}{n}\sum_{i=1}^n\sum_{k=1}^M\hat w_{ik}\,\hat C_{ik}\qquad\text{and}\qquad
\hat D\equiv\frac{\Delta u}{n}\sum_{i=1}^n\sum_{k=1}^M\hat w_{ik}.
\end{equation}
The denominator $\hat D$ is a $\sqrt n$-consistent estimator of the outcome density $f_Y(q)$ implied by the QR model. The estimator itself is a kernel-weighted average of the CQPEs $c(X_i)'\hat\beta(u_k)$ over all pairs $(i,k)$, with weights that concentrate on pairs whose fitted outcome $P_i'\hat\beta(u_k)$ lies close to $\hat q$. These pseudo-outcomes are the same simulated draws that underlie the counterfactual distributions of \citet{MM2005} and \citet{CFM2013}. 

\begin{figure}[!tb]\centering
\includegraphics[width=\linewidth]{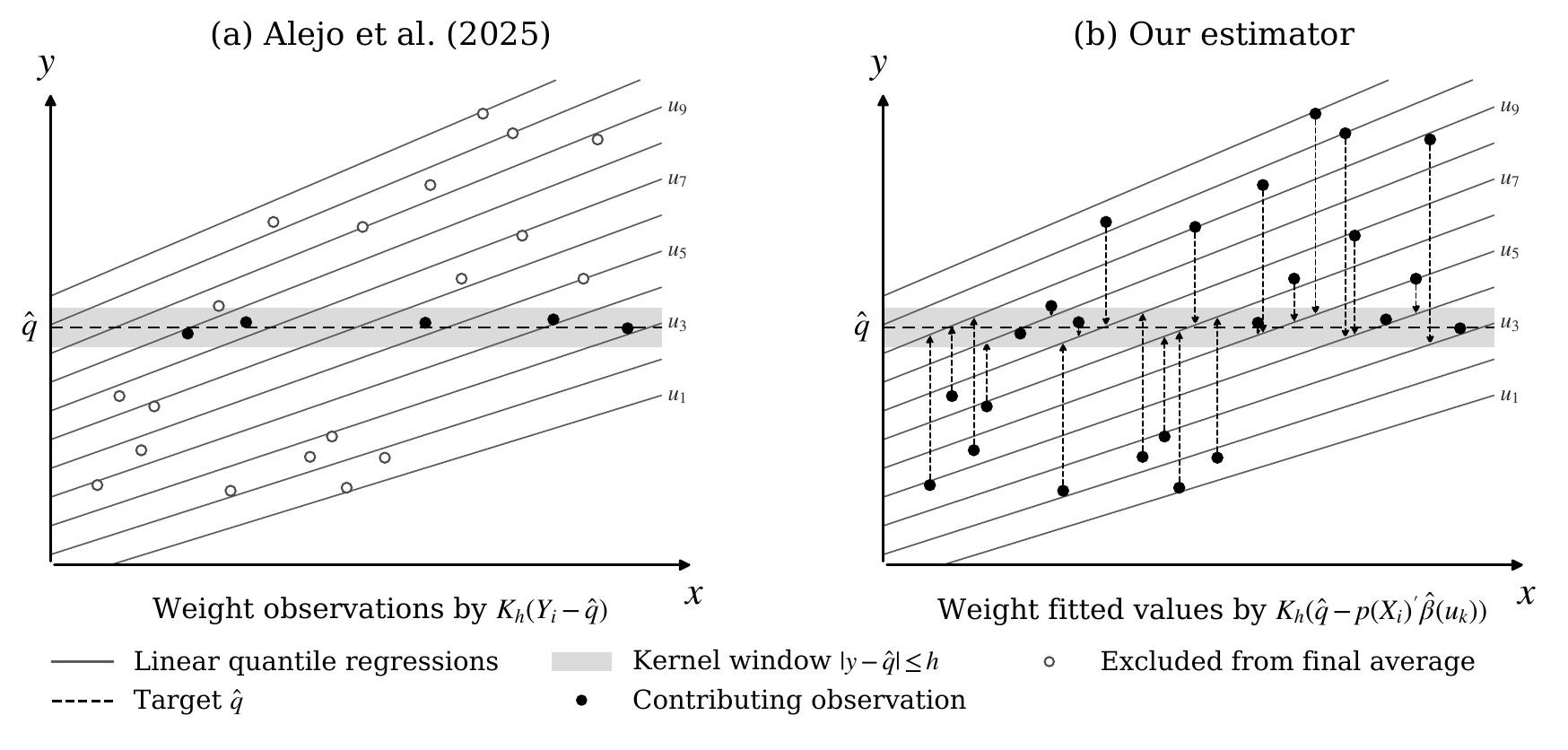}
\par
\caption{Kernel weights based on observed outcomes (a) and
fitted outcomes (b). The vertical arrows in panel (b) connect
observed outcomes outside the shaded band around $\hat q$
to fitted conditional quantiles within the band at the same
$X_i$.}${}$
\label{fig:intuition}
\end{figure}

\paragraph{Relation to \citet{AGMM2024}.}
The estimator of \citet{AGMM2024} instead averages the matched CQPEs $c(X_i)'\hat\beta(\hat\xi(X_i))$ only over the observations whose outcomes $Y_i$ are close to $\hat q$, as
\begin{equation}\label{eq:nw}
\hat\theta_{NW}\equiv\frac{\sum_iK_{h}(Y_i-\hat q)\,c(X_i)'\hat\beta(\hat\xi(X_i))}{\sum_iK_{h}(Y_i-\hat q)},
\end{equation}
where $\hat\xi(x)$ solves $p(x)'\hat\beta(\hat\xi(x))=\hat q$. In \eqref{eq:nw}, only the observations with $Y_i$ near $\hat q$ receive weight, and this is where the $\sqrt{nh}$ term comes from in their asymptotic analysis. In \eqref{eq:cf} and \eqref{eq:est}, by contrast, every $X_i$ contributes through the quantile indices $u_k$ that bring its fitted value close to $\hat q$. In other words, \eqref{eq:nw} uses only local information, whereas \eqref{eq:cf} and \eqref{eq:est} use global information to allow for $\sqrt{n}$-consistency. Figure~\ref{fig:intuition} illustrates this intuition visually.
In the left panel, only the observations within the shaded band, indicated by filled circles, contribute to estimation. In the right panel, by contrast, even observations outside the shaded band contribute by evaluating their fitted outcomes at appropriate conditional quantile indices $u$, as illustrated by the vertical arrows. We emphasize that this vertical relocation is possible because, under the conditional quantile representation, the quantile index $U$ is uniformly distributed and independent of $X$, allowing us to freely vary $U$ while holding $X$ fixed. Consequently, for our estimator, all observations contribute to estimation, as indicated by the filled circles to allow for $\sqrt{n}$-consistency.
$\blacktriangle$

\bigskip

We take $\hat\theta_{CF}$ defined in \eqref{eq:cf} as our main estimator because Theorem~\ref{thm:main} establishes its properties without imposing an additional stochastic equicontinuity condition. The full-sample estimator $\hat\theta$ defined in \eqref{eq:est} requires only one fit of the QR process, and its theory needs in addition a stochastic equicontinuity condition (Assumption~\ref{ass:se}). In our simulations, the two estimators are almost perfectly correlated (cf. Appendix~\ref{sec:mc-cf}), so $\hat\theta$ serves as a convenient approximation when computation is a concern. Since a single sample split introduces some randomness, one can also average $\hat\theta_{CF}$ over several random splits, as is common in the double machine learning literature \citep[e.g.,][]{CCDDHNR2018}. In our application, the estimates vary across ten splits by less than an eighth of a standard error.

For empirical use, we summarize the implementation of the proposed procedure as an algorithm.

\paragraph{Algorithm.}
\begin{enumerate}[leftmargin=*,itemsep=3pt]
\item \emph{Grid and bandwidth.} Choose an equally spaced grid $u_1<\dots<u_M$ covering the quantile levels matched to $q_\tau$ by essentially all observations, a kernel $K$, and a bandwidth $h_\ell$ for each fold. (We use $u_k=k/200$, $k=1,\dots,199$, the Gaussian kernel, and $h_\ell=0.9\,\widehat{\mathrm{sd}}_{-\ell}(Y)\,n^{-0.3}$, where $\widehat{\mathrm{sd}}_{-\ell}(Y)$ is the standard deviation of $Y$ outside $I_\ell$.)
\item \emph{First step.} For each fold $\ell=1,\dots,L$, estimate the QR process $\{\hat\beta_{-\ell}(u_k) : k=1,\dots,M\}$ from the observations outside $I_\ell$, for example by standard QR \citep{KB1978} or by convolution-smoothed QR \citep{FGH2021,HPTZ2023}, together with the sample $\tau$-quantile $\hat q_{-\ell}$. For convolution-smoothed QR, the smoothing bandwidth $b_n$ of the QR objective should satisfy $\sqrt n\,b_n^2\to0$, cf. the discussion of Assumption~\ref{ass:first}. (In the application, we use $b_n=\widehat{\mathrm{sd}}(r)\,\{(d+\log n)/n\}^{0.3}$, where $r$ are the residuals of a preliminary least-squares fit on the same observations. This choice also satisfies $nb_n^3/\log n\to\infty$.)
\item \emph{Pseudo-outcomes.} For each $i\in I_\ell$ and each $k$, compute the fitted outcome $\hat Y_{ik}\equiv P_i'\hat\beta_{-\ell}(u_k)$, the CQPE $\hat C_{ik}\equiv c(X_i)'\hat\beta_{-\ell}(u_k)$, and the weight $\hat w_{ik}\equiv K_{h_\ell}(\hat q_{-\ell}-\hat Y_{ik})$, as in \eqref{eq:cf}. This gives three $n\times M$ matrices.
\item \emph{Estimate.} Compute $\hat\theta_{CF}=\sum_{i,k}\hat w_{ik}\hat C_{ik}/\sum_{i,k}\hat w_{ik}$. The mesh $\Delta u$ cancels from the ratio. Optionally, average over several random splits.
\item \emph{Standard error.} Compute $\hat\psi_i$, $i=1,\dots,n$, as in Corollary~\ref{cor:var} from the full-sample QR process, set $\hat V=n^{-1}\sum_i(\hat\psi_i-\bar{\hat\psi})^2$, and report $\hat\theta_{CF}\pm1.96\,(\hat V/n)^{1/2}$.
\end{enumerate}

\bigskip

For $n\approx 28{,}000$ and $M=199$ quantile levels, computing the QR process, the estimator, and its standard error takes a few seconds per fit of the QR process. The bandwidth $h_\ell=0.9\,\widehat{\mathrm{sd}}_{-\ell}(Y)\,n^{-0.3}$ lies in the window $n^{-1/3}\ll h\ll n^{-1/4}$ required by our theory (Theorem~\ref{thm:main} and Corollary~\ref{cor:var}).\footnote{Assumption~\ref{ass:bw} uses a compactly supported kernel to keep the proofs short. The arguments carry over to kernels with exponentially decaying tails, such as the Gaussian, with routine changes.}  Halving or doubling $h$ has little effect on the estimates in the application (Section~\ref{sec:app}) or on the root mean squared error in the CPS-calibrated design (Appendix~\ref{app:mc-more}). With $M=199$, the grid mesh is $\Delta u=0.005$. The theory lets the number of grid points grow with $n$, so that $\Delta u=o(h)$, while $M$ is fixed in practice. In the application, doubling or quadrupling $M$ moves the estimates by less than 0.2\% and the standard errors by less than 1\%, but at $h/2$ the standard error at $\tau=0.1$ moves by up to 7\%, so a finer grid is advisable in practice when the bandwidth is small. Because the theory treats the grid sum itself as the estimator and uses $\hat\beta$ only at the grid points, it applies to standard QR, for which $\hat\beta(u)$ is a step function in $u$, as well as to smoothed QR.

\section{Asymptotic Theory}\label{sec:theory}

In this section, we develop the asymptotic theory for the proposed estimators. We state the regularity conditions, establish $\sqrt{n}$ asymptotic normality, and derive the influence function and a consistent variance estimator. We also discuss the mechanisms underlying the parametric convergence rate and highlight the role of the quantile regression specification in achieving this rate by contrasting it with distribution regression.

\subsection{Assumptions}
Let $I_u\equiv P'\beta(u)$ denote the index at quantile level $u$. For a function $g$ of $X$, define the density-weighted conditional moment
\[
M_g(u,t)\equiv\E[g(X)\mid I_u=t]\,f_{I_u}(t),
\]
so that $\E[\varphi(I_u)g(X)]=\int\varphi(t)M_g(u,t)\,dt$ for functions $\varphi$ that vanish outside a neighborhood of $q$. Finally, let $J(u)\equiv\E[f(P'\beta(u)\mid X)PP']$ denote the Jacobian of the QR moment condition.

We state the following four assumptions for establishing $\sqrt{n}$ asymptotic normality.

\begin{assumption}[Model]\label{ass:model}
(i) $(Y_i,X_i)$ are i.i.d., $P=p(X)$ has compact support, and $c(x)$ is bounded on the support of $X$. (ii) \eqref{eq:lqr} holds with $\beta\in C^3(\U)$ and $\inf_{u\in\U,x\in\X}p(x)'\dot\beta(u)>0$. (iii) For some $\epsilon>0$, $\xi_t(x)\in[u_\ell+\epsilon,u_h-\epsilon]$ for all $x\in\X$ and $|t-q|\le\epsilon$. (iv) $f_Y(q)>0$, and the eigenvalues of $J(u)$ are bounded away from zero uniformly in $u\in\U$.
\end{assumption}

\begin{assumption}[Index smoothness]\label{ass:index}
Let $\mathcal B_\epsilon\equiv\{b\in\mathbb R^d:\inf_{u\in\U}\|b-\beta(u)\|\le\epsilon\}$. For every $b\in\mathcal B_\epsilon$, the distribution of $P'b$ restricted to $[q-\epsilon,q+\epsilon]$ has a density $f_{P'b}$, and we write $M_g(b,t)\equiv\E[g(X)\mid P'b=t]\,f_{P'b}(t)$ for $t$ in this interval. For every $g(X)$ that is a product of at most three entries of $(P,c(X))$, the map $t\mapsto M_g(b,t)$ is twice continuously differentiable on $[q-\epsilon,q+\epsilon]$, and its derivatives up to order two are bounded uniformly in $b\in\mathcal B_\epsilon$. We write $M_g(u,t)=M_g(\beta(u),t)$.
\end{assumption}

\begin{assumption}[First step]\label{ass:first}
(i) $\sup_{u\in\U}\|\hat\beta(u)-\beta(u)\|=O_p(\sqrt{\log n/n})$. (ii) Uniformly in $u\in\U$,
\[
\hat\beta(u)-\beta(u)=J(u)^{-1}\frac1n\sum_{i=1}^nP_i\big(u-\1\{Y_i\le P_i'\beta(u)\}\big)+o_p(n^{-1/2}).
\]
(iii) $\hat q$ is the sample $\tau$-quantile of $Y$. (iv) For the cross-fitted estimator, (i)--(iii) hold for $(\hat\beta_{-\ell},\hat q_{-\ell})$, with the averages taken over the observations outside $I_\ell$.
\end{assumption}

\begin{assumption}[Kernel, bandwidth and grid]\label{ass:bw}
$K$ is a symmetric, twice continuously differentiable probability density with support in $[-1,1]$. The bandwidth is either a deterministic sequence $h=\bar h_n$ or, for the cross-fitted estimator, a set of fold-specific bandwidths $h_\ell$, each computed from the observations outside $I_\ell$, with $\Pr(c\bar h_n\le h_\ell\le C\bar h_n\ \text{for all}\ \ell)\to1$ for constants $0<c\le C<\infty$. In either case $\bar h_n\to0$, $\sqrt n\,\bar h_n^2\to0$, and $n\bar h_n^2/\log n\to\infty$. The grid is equally spaced with mesh $\Delta u=o(\bar h_n)$, and the sums in \eqref{eq:g} are midpoint sums over $\U$.
\end{assumption}

Assumptions~\ref{ass:model} and \ref{ass:index} are structural restrictions on the data-generating process. Assumption~\ref{ass:model} maintains the QR model with a smooth coefficient process and strictly increasing conditional quantile functions, and requires the quantile levels matched to outcomes near $q$ to lie in the interior of $\U$. Apart from compact support of $P$ and boundedness of $c$, which Remark~\ref{rem:support} discusses, these conditions are of the same kind as those of \citet{AGMM2024}. Smoothness of $\beta$ of order three matches the $r+1=3$ derivatives that \citet[Assumption~4]{AGMM2024} impose with a second-order kernel. Under these conditions, $f(t\mid x)$ and all functions of $(t,x)$ used below are $C^2$ in $t$ near $q$, uniformly in $x$.

Assumption~\ref{ass:index} asks that some continuously distributed covariate move the index $P'b$ smoothly. Provided that $p(x)$ and $c(x)$ are sufficiently smooth in $W$, it holds, for instance, if a component $W$ of $X$ (possibly $X_1$ itself) has a conditional density given the remaining components that is $C^2$ on $\mathbb R$ with bounded derivatives, and $\partial_wp(x)'b$ is bounded away from zero, uniformly in $x$ and $b\in\mathcal B_\epsilon$ with $p(x)'b$ near $q$. On a compact support, this means that the density vanishes at the boundary together with its first two derivatives. A continuous covariate is needed anyway to define the UQPE, so the assumption is a natural one for the partial effect of a continuous covariate. The condition concerns the distribution of the index only near $q$, and atoms or other irregularities away from $q$ are allowed. 

Assumptions~\ref{ass:first} and \ref{ass:bw} concern the estimation procedure. Assumption~\ref{ass:first} is the uniform Bahadur representation of the QR process. It holds for standard QR under the conditions of \citet{ACF2006} and for convolution-smoothed QR under the conditions of \citet{FGH2021} and \citet{HPTZ2023}. For smoothed QR, two conditions on the smoothing bandwidth $b_n$ of the QR objective matter. First, the representation in (ii) is centered at $\beta(u)$ only if the smoothing bias of order $b_n^2$ is $o(n^{-1/2})$, that is, $\sqrt n\,b_n^2\to0$. Otherwise, the expansion of $\hat\theta$ acquires a bias term of order $b_n^2$. Second, the expansion of \citet{FGH2021} that is uniform in the quantile level is stated under a condition equivalent to $nb_n^3/\log n\to\infty$. Under both conditions, the smoothed score in that expansion can be replaced by the indicator score in (ii) at a cost of $o_p(n^{-1/2})$. \citet{HPTZ2023} establish Bahadur representations under weaker conditions on $b_n$, including $b_n\propto\{(d+\log n)/n\}^{2/5}$, but for a fixed quantile level. In the application, we use $b_n\propto\{(d+\log n)/n\}^{0.3}$, which satisfies both conditions. The simulations use the exponent $0.4$, which satisfies the first condition and is covered by \citet{HPTZ2023} pointwise in $u$. A version of their result that is uniform in $u$ is not established here. In the CPS data, the two exponents give estimates that differ by at most 0.34\% and standard errors that differ by at most 1.2\%. Part (iv) is automatic when (i)--(iii) hold for samples of size $(1-1/L)n$. Assumption~\ref{ass:bw} allows any bandwidth between roughly $n^{-1/2}$ and $n^{-1/4}$. Below, we write $h$ for $\bar h_n$ when no confusion arises. The fold-specific bandwidths $h_\ell=0.9\,\widehat{\mathrm{sd}}_{-\ell}(Y)\,n^{-0.3}$ of the Algorithm satisfy the condition with $\bar h_n=n^{-0.3}$ whenever $0<\Var(Y)<\infty$. 

\begin{remark}[Compact support]\label{rem:support}
Compact support of $P$ and boundedness of $c$ are stronger than the moment condition $\E|X|<\infty$ used by \citet{AGMM2024}. They simplify the uniform bounds in the proofs and could be replaced by moment conditions at the cost of longer arguments, which we do not pursue. For polynomial $p$, boundedness of $c$ follows from compact support. Compact support is also often needed for \eqref{eq:lqr} itself, since monotonicity of $u\mapsto p(x)'\beta(u)$ for every $x$ in the support can fail on an unbounded support when the slopes vary with $u$. In the location-scale designs of \citet{AGMM2024}, for example, $p(x)'\dot\beta(u)>0$ requires $1+\theta x>0$, which holds for normal $X$ except on an event of negligible probability. It is not always needed, however. For example, $Q(u\mid x)=u(1+x)$ with $x\ge0$ is a valid QR model on an unbounded support.
$\blacktriangle$
\end{remark}

While Assumptions~\ref{ass:model}--\ref{ass:bw} suffice for our cross-fitted estimator, an additional condition is needed for the full-sample estimator. To state it, we write the summands of $\hat N$ and $\hat D$ as functions of a candidate first step. For a candidate value $(b,t)$ of $(\beta,q)$, where $b$ is a function on the grid, let
\begin{equation}\label{eq:g}
g_{b,t}(x)\equiv\big(g^D_{b,t}(x),\,g^N_{b,t}(x)\big)'\equiv\sum_{k=1}^M\Delta u\,K_h\big(t-p(x)'b(u_k)\big)\,\big(1,\ c(x)'b(u_k)\big)',
\end{equation}
so that $(\hat D,\hat N)'=\Pn g_{\hat\beta,\hat q}$.

\begin{assumption}[Stochastic equicontinuity]\label{ass:se}
$(\Pn-\mathbb P)\big(g_{\hat\beta,\hat q}-g_{\beta,q}\big)=o_p(n^{-1/2})$, where $g_{b,t}$ is defined in \eqref{eq:g}.
\end{assumption}

By \eqref{eq:cont} in the proof of Theorem~\ref{thm:main}(a), $\sup_x\|g_{b,t}(x)-g_{\beta,q}(x)\|=O(r/h)$ whenever $\sup_u\|b(u)-\beta(u)\|+|t-q|\le r\le h$. For the cross-fitted estimator, where $(\hat\beta_{-\ell},\hat q_{-\ell})$ are independent of the observations being averaged, this bound takes the place of Assumption~\ref{ass:se} \citep{CEINR2022}. For the full-sample estimator we impose it. It would follow from a suitable maximal inequality for the class $\{g_{b,t}\}$ indexed by monotone processes $b$.

\subsection{Asymptotic Normality}\label{sec:normal}

We now establish $\sqrt{n}$ asymptotic normality.

\begin{theorem}[Asymptotic normality]\label{thm:main}
(a) If Assumptions~\ref{ass:model}, \ref{ass:index}, \ref{ass:first} and \ref{ass:bw} are satisfied, then the cross-fitted estimator \eqref{eq:cf} with a fixed number of folds $L$ satisfies
\[
\sqrt n(\hat\theta_{CF}-\theta)=\frac{1}{\sqrt n}\sum_{i=1}^n\psi(Y_i,X_i)+o_p(1)\ \xrightarrow{d}\ N\big(0,V\big),\qquad\text{where}\qquad V\equiv\E[\psi(Y,X)^2].
\]
(b) If, in addition, Assumption~\ref{ass:se} is satisfied, the same holds for the full-sample estimator $\hat\theta$ in \eqref{eq:est}. In both cases
$\psi=\psi^X+\psi^\beta+\psi^q$ with
\begin{align*}
&\psi^X(X)=\frac{f(q\mid X)\,\{m(X)-\theta\}}{f_Y(q)}, &&\text{(sampling of $X$)}\\
&\psi^\beta(Y,X)=\int_\U a(u)'J(u)^{-1}P\,\big(u-\1\{Y\le P'\beta(u)\}\big)\,du, &&\text{(QR process)}\\
&\psi^q(Y)=\theta'(q)\,\frac{\tau-\1\{Y\le q\}}{f_Y(q)}, &&\text{(sample quantile)}
\end{align*}
where
\[
a(u)\equiv\frac{-\partial_tM_{\eta_u}(u,q)+M_{c}(u,q)}{f_Y(q)},\qquad \eta_u(X)\equiv P\,\{c(X)'\beta(u)-\theta\},
\]
and $\theta'(q)$ is the derivative at $t=q$ of the UQPE, $\theta(t)\equiv\E[f(t\mid X)\,c(X)'\beta(\xi_t(X))]/\E[f(t\mid X)]$, at outcome value $t$.
\end{theorem}

Since $\E[\psi^\beta\mid X]=0$ under \eqref{eq:lqr}, $\psi^X$ and $\psi^\beta$ are uncorrelated, whereas $\psi^q$ is generally correlated with both. The sample averages of all three influence function
components are of order $O_p(n^{-1/2})$, and the bandwidth does not enter $V$. As in \citet{EJ2012} and in the dyadic setting of \citet{GNP2024}, the rate does not depend on where $h$ lies in the admissible window.

While the formal proof is deferred to Appendix~\ref{app:proofs}, we briefly highlight its key components here because they show where the parametric rate comes from. For the full-sample estimator,
\begin{equation}\label{eq:dec-main}
\hat N-\theta\hat D=T_1+T_2+T_3,
\end{equation}
where $T_1\equiv\Pn\{g^N_{\beta,q}-\theta g^D_{\beta,q}\}$ is the oracle term evaluated at the true $(\beta,q)$, $T_2$ is the stochastic equicontinuity term of Assumption~\ref{ass:se}, and $T_3\equiv(N-\theta D)(\hat\beta,\hat q)-(N-\theta D)(\beta,q)$ is the change in the population moment $(D,N)(b,t)\equiv\E\,g_{b,t}(X)$. The oracle term is an average of $n$ i.i.d.\ bounded terms. With the integral over $u$ in place of the grid sum, each of them equals $f(q\mid X_i)\{m(X_i)-\theta\}+O(h^2)$, and the additional grid error is negligible after averaging (Appendix~\ref{app:grid}). The oracle term thus gives $\psi^X$. The term $T_2$ is negligible by Assumption~\ref{ass:se}; for $\hat\theta_{CF}$, it is negligible because the first step is computed from other folds. The term $T_3$ gives $\psi^\beta$ and $\psi^q$. It is the only place where the estimation error of the QR process enters, and it is where Assumption~\ref{ass:index} is used.

The mechanism behind this result can be described as two averaging steps, which correspond to $\psi^X$ and $\psi^\beta$.

\paragraph{First step: the outcome is integrated out.} Conditionally on $X_i$, the weight $K_h(Y_i-q)$ in \eqref{eq:nw} has mean $f(q\mid X_i)+O(h^2)$ and variance of order $1/h$. The proposed estimator replaces this weight by its conditional mean, which the model allows us to compute. By the change of variables $t=P_i'\beta(u)$,
\[
g^D_{\beta,q}(X_i)\approx\int_\U K_h\big(q-P_i'\beta(u)\big)\,du=f(q\mid X_i)+O(h^2).
\]
The integral over $u$ is a computation rather than a sample average, so the conditional variance of $K_h(Y_i-q)$, which is the source of the $\sqrt{nh}$ term, does not arise. This is in the spirit of Rao--Blackwellization and close to \citet{CR1996}, who integrate out the uniform random variables of Monte Carlo sampling schemes.

In effect, $\hat\theta_{NW}$ uses the roughly $2nhf_Y(q)$ observations with outcomes near $q$, whereas our proposed estimator uses all $n$ observations, each weighted by the model-implied density of its outcome at $q$. The variance that this removes is that of the $\sqrt{nh}$ term of $\hat\theta_{NW}$,
\[
\frac{R_K\,\sigma^2_\tau}{nh\,f_Y(q)},\qquad\text{where}\qquad \sigma^2_\tau\equiv\Var\big(m(X)\mid Y=q\big)\quad\text{and}\quad R_K\equiv\int K^2.
\]
The gain is, therefore, large when the CQPE varies across the individuals with outcomes near $q$.

\paragraph{Second step: slope errors average out.} The first step alone does not deliver the parametric rate. The weight $f(q\mid X_i)=1/\{P_i'\dot\beta(\xi(X_i))\}$ involves the derivative of the QR process at the matched level, which cannot be estimated at the $\sqrt n$ rate at a fixed point. In the estimator, the error $\Delta(u)\equiv\hat\beta(u)-\beta(u)$ enters through the derivative of the kernel, which is of order $h^{-2}$. Averaging over $X$ changes this. Integration by parts gives
\[
\E\big[K_h'(q-I_u)\,g(X)\big]=\int K_h'(q-t)\,M_g(u,t)\,dt=\int K_h(q-t)\,\partial_tM_g(u,t)\,dt\ \longrightarrow\ \partial_tM_g(u,q),
\]
which is bounded uniformly in $h$. The derivative moves from the kernel to the distribution of the index, and the leading contribution of the QR estimation error to $T_3/f_Y(q)$ becomes $\int_\U a(u)'\Delta(u)\,du$, a smooth linear functional of $\Delta$ rather than of its derivative. Since $\Delta$ is of order $n^{-1/2}$ uniformly in $u$, so is $T_3$. Assumption~\ref{ass:index} is what makes this step valid. In words, an error in $\dot\beta$ at level $u$ affects only the individuals whose matched level $\xi(X)$ lies near $u$. A continuous covariate spreads the matched levels over $\U$, so these local errors average out.

\bigskip

Section~\ref{sec:dr} discusses the role of the quantile regression model in enabling the second averaging step, in contrast to the first averaging step, which is also possible under distribution regression. Appendix~\ref{sec:examples} presents two examples illustrating when Assumption~\ref{ass:index} holds and what happens when it fails.

\paragraph{A V-statistic view.} Substituting the Bahadur representation of Assumption~\ref{ass:first}, the sample analogue of $T_3$ is a V-statistic of order two in $Z_i=(Y_i,X_i)$, in which observation $i$ supplies the covariate value and observation $j$ supplies the score of the QR process. Its projection onto $Z_j$ gives $\psi^\beta$. Its projection onto $Z_i$ vanishes because the score has mean zero at every $u$, and its degenerate part is of smaller order. This projection argument parallels those underlying the parametric rates of the regression-based density estimator of \citet{EJ2012} and the dyadic density
estimator of \citet*{GNP2024}. In our setting, the leading contribution from the first-step estimation error arises from the projection onto the observation supplying the QR score.

\paragraph{Functional regularity.}
The averaging argument also has a functional interpretation. In the framework of
\citet{vdV1991}, regular $\sqrt n$ estimation requires pathwise differentiability
of the estimand relative to the observed-data model. \citet{Escanciano2023} develops this perspective for structural models with nonparametric unobserved heterogeneity,
showing that functionals of its distribution can be identified while having infinite efficiency bounds. In our calculation, Assumption~\ref{ass:index} makes the leading QR estimation error enter through the bounded linear functional
$\int_\U a(u)'\Delta(u)\,du$. Combining this expansion with the uniform Bahadur representation in Assumption~\ref{ass:first} gives the square-integrable
contribution $\psi^\beta$ in Theorem~\ref{thm:main}. This provides an explanation for the finite-variance first-step term in our asymptotic expansion.

The comparison with \citet{EJ2012} also highlights the role of monotonicity. Strict monotonicity of $u\mapsto p(x)'\beta(u)$ under Assumption~\ref{ass:model} permits integration over the quantile index but does not guarantee index smoothness. Assumption~\ref{ass:index}, in turn, can accommodate nonmonotonicity
in the covariate of interest when the critical values are uniformly separated from $q$ and the remaining smoothness conditions hold, or when another continuous covariate ensures index smoothness. A turning point generating a singular index density near $q$, however, can invalidate the assumption. See Example~\ref{ex:fail}.

Thus, our $\sqrt n$ result accommodates conditional quantile profiles that are nonmonotone in the covariates whenever the required index smoothness holds. Failure of this sufficient condition does not itself establish a slower rate for the UQPE, since the weights in the target and possible cancellations also matter. Characterizing rates in such cases requires a separate analysis. The uniform extension in Section~\ref{sec:uniform} concerns quantile indices for a fixed data-generating distribution satisfying the stated conditions, and it does not establish uniformity over distributions approaching a failure of index smoothness.

\subsection{Variance Estimation}
The influence function in Theorem~\ref{thm:main} suggests a plug-in variance estimator. Each component has a sample counterpart that is available in closed form from \eqref{eq:est}.

\begin{corollary}[Variance estimation]\label{cor:var}
Let $\hat\psi_i\equiv\hat\psi^X_i+\hat\psi^\beta_i+\hat\psi^q_i$, where
\begin{align*}
\hat\psi^X_i&=\big(\hat N_i-\hat\theta\hat D_i\big)/\hat D,\qquad (\hat D_i,\hat N_i)'\equiv g_{\hat\beta,\hat q}(X_i),\\
\hat\psi^\beta_i&=\sum_k \hat g_k'\hat J(u_k)^{-1}P_i\big(u_k-\1\{Y_i\le P_i'\hat\beta(u_k)\}\big),\qquad
\hat g_k\equiv\partial\hat\theta/\partial\hat\beta(u_k),\\
\hat\psi^q_i&=\big(\partial\hat\theta/\partial\hat q\big)\,(\tau-\1\{Y_i\le\hat q\})/\hat D,
\end{align*}
and $\hat J(u)$ is an estimator of $J(u)$ with $\sup_u\|\hat J(u)-J(u)\|=o_p(1)$, for example the Hessian of the smoothed QR objective. If Assumptions~\ref{ass:model}--\ref{ass:bw} are satisfied and, in addition, $nh^3/\log n\to\infty$, then $\hat V\equiv n^{-1}\sum_i(\hat\psi_i-\bar{\hat\psi})^2\xrightarrow{p}V$. If, moreover, $V>0$, then $\sqrt n(\hat\theta_{CF}-\theta)/\hat V^{1/2}\xrightarrow{d}N(0,1)$.
\end{corollary}

The same $\hat V$ is used for $\hat\theta_{CF}$, since both estimators have the influence function $\psi$. Corollary~\ref{cor:var} does not require Assumption~\ref{ass:se}, so inference based on $\hat\theta_{CF}$ requires no stochastic equicontinuity condition beyond the assumptions stated in the corollary. As an alternative, the pairs bootstrap of the whole procedure can be used. We do not prove its validity, but in our simulations and in the application its standard errors are close to those of Corollary~\ref{cor:var}.

\subsection{The Role of the Quantile Regression Model}\label{sec:dr}
Theorem~\ref{thm:main} does not follow merely from modeling the conditional distribution parametrically in $x$. To see this, consider the distribution regression (DR) model of \citet{FP1995} and \citet{CFM2013},
\begin{equation}\label{eq:dr}
F_{Y|X}(y\mid x)=\Lambda\big(p(x)'\gamma(y)\big),\qquad y\in\mathcal Y,
\end{equation}
with a known link $\Lambda$ and $\lambda\equiv\Lambda'$. This model is as parametric in $x$ as \eqref{eq:lqr} and is the main alternative first step in \citet{CFM2013}.

The first averaging step is available under \eqref{eq:dr} as well, because \eqref{eq:dr} also determines $f(q\mid x)$. With $\gamma$ known, the reweighted estimator would be $\sqrt n$-consistent. The two models differ in the second step. Their conditional densities at $q$ are
\[
f(q\mid x)=\frac{1}{p(x)'\dot\beta(\xi(x))}\quad\text{under \eqref{eq:lqr}};\qquad\text{and}\qquad
f(q\mid x)=\lambda\big(p(x)'\gamma(q)\big)\,p(x)'\dot\gamma(q)\quad\text{under \eqref{eq:dr}}.
\]
Under \eqref{eq:lqr}, the derivative of the coefficient process is evaluated at $\xi(x)$, which varies with $x$, so averaging over $X$ smooths it. Under \eqref{eq:dr}, it is evaluated at $y=q$ for everyone, so averaging does not help. Accordingly,
\[
\theta=-\frac{\E\big[\lambda\big(P'\gamma(q)\big)\,c(X)'\gamma(q)\big]}{\E\big[\lambda\big(P'\gamma(q)\big)\,P'\dot\gamma(q)\big]}
\]
depends on $\dot\gamma$ at the single point $q$.

The same contrast can be stated in terms of the data. Under \eqref{eq:lqr}, linearity in $x$ links individuals at the same quantile level, and these individuals have different outcomes, so the density at $q$ is informed by observations with outcomes far from $q$. Under \eqref{eq:dr}, it links individuals at the same outcome value, and $\dot\gamma(q)$ is informed only by observations with outcomes near $q$. The next proposition shows that the difference matters, in the sense that, under DR, the UQPE is not $\sqrt n$-estimable even in a very regular submodel.

\begin{proposition}[Irregularity under distribution regression]\label{prop:dr}
Consider the transformation submodel of \eqref{eq:dr},
\[
F_{Y|X}(y\mid x)=\Lambda\big(g(y)-x'\beta\big),
\]
in which $\Lambda$ is known with a density $\lambda$ that is positive and has a bounded derivative, $\beta$ is known with $\beta_1\ne0$, $X$ has a known distribution with compact support, and $g$ is an unknown strictly increasing function with $\Lambda(g(y)-x'\beta)\to0$ or $1$ as $y\to-\infty$ or $+\infty$, which belongs to the class $\mathcal G_s$ of such functions with $g'\ge c_0$ and $\|g\|_{C^{s+1}[q-\epsilon,q+\epsilon]}\le C_0$, for some integer $s\ge1$ and $\epsilon>0$. Suppose that $\mathcal G_s$ contains an interior point, that is, a $g_0$ with $g_0'\ge c_0+\eta$ and $\|g_0\|_{C^{s+1}[q-\epsilon,q+\epsilon]}\le C_0-\eta$ for some $\eta>0$. Then $\theta=\beta_1/g'(q)$, and there are $c>0$ and $g_n\in\mathcal G_s$ such that, with $P_0$ and $P_n$ the distributions of $(Y,X)$ under $g_0$ and $g_n$,
\[
\liminf_{n\to\infty}\ \inf_{T_n}\ \max_{P\in\{P_0,P_n\}}\Pr_P\Big(|T_n-\theta(P)|\ge c\,n^{-s/(2s+1)}\Big)>0,
\]
where the infimum is over all estimators based on $n$ i.i.d.\ observations. In particular, no estimator is $\sqrt n$-consistent uniformly over $\mathcal G_s$. For $s=2$, which corresponds to the smoothness in
Assumption~\ref{ass:model}(ii), no estimator attains a convergence rate faster than $n^{-2/5}$ uniformly
over $\mathcal G_s$, the rate of $\sqrt{nh}$-estimators with $h\propto n^{-1/5}$.
\end{proposition}

Proposition~\ref{prop:dr} is a local minimax statement, whereas Theorem~\ref{thm:main} is pointwise in the data-generating distribution. Uniform validity over a class of data-generating distributions would require the regularity conditions and stochastic remainders to hold uniformly over that class. We do not pursue that extension here. Section~\ref{sec:uniform} instead establishes simultaneous inference over quantile indices for a fixed data-generating distribution.

The idea of the proof is simple. Perturbing $g$ by $h^{s+1}\kappa((y-q)/h)$, with $\kappa$ smooth and compactly supported, $\kappa(0)=0$, $\kappa'(0)=1$ and $h=n^{-1/(2s+1)}$, changes the conditional density of $Y$ by $O(h^s)$ and only near $q$, so the two distributions cannot be told apart, but it changes $g'(q)$, and hence $\theta$, by $h^s$. The analogous perturbation under QR, $\beta(u)+h^{s+1}\kappa((u-u_0)/h)e$, also changes the conditional densities by $O(h^s)$ on a set of probability $O(h)$. Its effect on $\theta$, however, is only $\int_\U\tilde a(u)'e\,h^{s+1}\kappa((u-u_0)/h)\,du+O(h^{2s+2})=O(h^{s+2})=o(n^{-1/2})$, where $\tilde a(u)\equiv a(u)+\theta'(q)M_P(u,q)/f_Y(q)$ also accounts for the change in the $\tau$-quantile $q$ that the perturbation induces. This is because each $x$ meets the perturbation at a different level $\xi(x)$ and the effects average out. This is the same mechanism as the one described after Theorem~\ref{thm:main}. None of this affects the $\sqrt n$ results of \citet{CFM2013} for finite counterfactual changes. It concerns only their limit as the change tends to zero, for which the proposed QR-based estimator provides $\sqrt n$-inference, while DR-based finite differences target an irregular parameter.

\subsection{Uniform Inference}\label{sec:uniform}
Questions about the shape of the UQPE curve require inference across quantiles jointly. The averaging mechanism underlying our pointwise result also permits this extension, in the spirit of the uniform density inference of \citet{EJ2012}. Let $\mathcal T=[\underline\tau,\overline\tau]\subset(0,1)$ be a compact interval, write $\theta_\tau=\theta(q_\tau)$, and let $\hat\theta_{CF}(\tau)$ denote the cross-fitted estimator evaluated at $\tau$, reusing the same fold-specific QR fits and sample partition across $\mathcal T$. The model, interior-matching, and index-smoothness conditions must now hold on a common neighborhood of $[q_{\underline\tau},q_{\overline\tau}]$.

Appendix~\ref{app:uniform} gives sufficient conditions and complete proofs. 
The main text here summarizes the results.
Theorem~\ref{thm:uniform-alr} establishes the uniform expansion 
\begin{equation*}
\sup_{\tau\in\mathcal T}
\left|\sqrt n\{\hat\theta_{CF}(\tau)-\theta_\tau\}
      -\frac1{\sqrt n}\sum_{i=1}^n\psi_\tau(Y_i,X_i)\right|
=o_p(1),
\end{equation*}
where $\psi_\tau$ is the influence function evaluated at $q_\tau$. Consequently, the process $\{\sqrt n[\hat\theta_{CF}(\tau)-\theta_\tau]: \tau\in\mathcal T\}$ converges in $\ell^\infty(\mathcal T)$ to a centered Gaussian process $\mathbb G$ with covariance $\Gamma(s,\tau)=\E[\psi_s(Y,X)\psi_\tau(Y,X)]$ and continuous
sample paths. In particular, the estimator is uniformly $\sqrt n$-consistent over $\mathcal T$.

Theorem~\ref{thm:uniform-bands} justifies a Gaussian multiplier procedure based on the estimated influence functions. Let $\hat\sigma^2(\tau)$ estimate $\Gamma(\tau,\tau)$, and let $c^*_{1-\alpha,n}$ be the conditional $(1-\alpha)$-quantile of the supremum of the absolute studentized multiplier process. Then,
\begin{equation*}
\mathcal C_n(\tau)=
\left[\hat\theta_{CF}(\tau)
      \ \pm\ \frac{c^*_{1-\alpha,n}\hat\sigma(\tau)}{\sqrt n}\right]
\end{equation*}
satisfies $\Pr\{\theta_\tau\in\mathcal C_n(\tau) \text{ for every }\tau\in\mathcal T\}\to1-\alpha$. The procedure uses the same multipliers at every quantile and requires no re-estimation of the QR process for each draw. The appendix also states the additional uniform stochastic equicontinuity condition under which these results apply to the full-sample estimator.

\section{Simulation Studies}\label{sec:mc}
\subsection{Designs and Estimators}
We consider four designs. The first two are design A1 of \citet[eq.~(16)]{AGMM2024}:
\[
Y=1+X+(1+\theta X)\varepsilon,\qquad X\sim N(10,1),\quad \varepsilon\sim N(0,1),
\]
with $\theta=0$ (``location shift'') and $\theta=1$ (``location-scale''). In the location-shift design the CQPE is the same for everyone, and in the location-scale design it varies with $X$ but only little across the individuals at a given quantile (cf. Example~\ref{ex:ls}).\footnote{With normal $X$, monotonicity fails only on an event of negligible probability (see Remark~\ref{rem:support}). True UQPEs are computed by Monte Carlo integration with $4\times10^6$ draws.}

The third design (``heterogeneous'') is a simple variation in which the dispersion of the CQPE across the individuals at a given quantile is controlled by a single parameter $\gamma$, as in
\[
Y=1+X_2+\gamma\big(X_1-\tfrac38X_1^2\big)+\tfrac12\Phi^{-1}(U),
\]
where $X_1=1+Z$ and $Z$ has density $35(1-z^2)^3/32$ on $[-1,1]$, $X_2\sim N(0,1)$, and $U$ is uniform on $[0.005,0.995]$, all independent. The QR model holds with $p(x)=(1,x_1,x_1^2,x_2)'$. The CQPE of $X_1$ is $\gamma(1-\tfrac34X_1)$, which changes sign at $X_1=4/3$, as the CQPE of experience does in the CPS data. With $\gamma=0$ the covariate has no effect for anyone, and as $\gamma$ grows the CQPE varies more across the individuals at a given quantile. We use $\gamma=8$ unless stated otherwise, and Figure~\ref{fig:het} to be presented below varies $\gamma$ over $\{0,1,2,4,8\}$. The standard deviation of the CQPE among the individuals at the median of $Y$ is then 0, 0.25, 0.49, 0.96 and 1.77. The covariate $X_2$ keeps the index density smooth (Assumption~\ref{ass:index}).\footnote{True UQPEs are computed by Gauss--Legendre quadrature over $X_1$, the integral over $X_2$ being available in closed form, and agree with Monte Carlo integration with $4\times10^6$ draws.}

The fourth design (``CPS-calibrated'') is calibrated to the real-data application in Section~\ref{sec:app}, and is meant to reproduce its main features while satisfying the assumptions of Section~\ref{sec:theory}. We draw a covariate vector from the 28,155 CPS observations and perturb experience and education by independent noise with density $35(1-z^2)^3/32$ on $[-1,1]$, so that both become continuous with $C^2$ densities that vanish smoothly at the boundary. The QR process is $\beta(u)=A_0+A_1\Phi^{-1}(u)+A_2\{\Phi^{-1}(u)^2-1\}$, where $A_0,A_1,A_2\in\mathbb R^{10}$ are fitted by least squares to the CPS QR process of Section~\ref{sec:app} over $u\in[0.03,0.97]$, and $Y=p(X)'\beta(U)$ with $U$ uniform on $[0.005,0.995]$. As in the data, the CQPE of experience is heterogeneous and changes sign at about 30--35 years of experience.\footnote{True UQPEs are computed by Gauss--Legendre quadrature over the perturbations, which is accurate to about $2\times10^{-6}$, and agree with the formula of \citet{FFL2009} evaluated by numerical differentiation. The design satisfies Assumption~\ref{ass:index} and parts (i), (ii) and (iv) of Assumption~\ref{ass:model}.  Part (iii) fails for a small share of the density mass at $q_{0.1}$. Appendix~\ref{app:mc-more} discusses the resulting bias and reports coverage for this design in Panel~A of Table~\ref{tab:sim}.}

We compare our proposed estimator $\hat\theta$ with the estimator $\hat\theta_{NW}$ of \citet{AGMM2024}. Both use convolution-smoothed QR on $M=199$ quantile levels in the first step, with smoothing bandwidth $b_n=\widehat{\mathrm{sd}}(r)\{(d+\log n)/n\}^{0.4}$. (See the discussion of Assumption~\ref{ass:first}.) The bandwidth is $h=0.9\,\widehat{\mathrm{sd}}(Y)n^{-0.3}$ for $\hat\theta$ and $h=0.9\,\widehat{\mathrm{sd}}(Y)n^{-1/5}$ for $\hat\theta_{NW}$, as in \citet{AGMM2024}. We report the full-sample estimator $\hat\theta$, which is almost perfectly correlated with the cross-fitted estimator (cf. Appendix~\ref{sec:mc-cf}). The comparison of precision uses 1000 replications.

For inference, we use the plug-in standard error of Corollary~\ref{cor:var} for $\hat\theta$. For $\hat\theta_{NW}$ we follow \citet{AGMM2024}, who base inference on the pairs bootstrap of the whole procedure (their Remark~6 and Table~7), and use normal intervals with $B=100$ bootstrap draws. For comparison, we also apply the same bootstrap to $\hat\theta$. Because the bootstrap is costly, these experiments use 250 replications in the designs of \citet{AGMM2024}, with $n\in\{500,2000\}$, and 200 and 100 replications in the CPS-calibrated design, with $n=2000$ and $n=5000$.\footnote{A bootstrap resample in which the QR first step is singular at some quantile level is drawn again. This happens in fewer than 0.1\% of the resamples in the CPS-calibrated design, where some regressors are dummy variables, and never in the designs of \citet{AGMM2024}.}

\subsection{Results}

\input{tab_main.tex}

Table~\ref{tab:main} reports the root mean squared errors of the two estimators. Three findings stand out.

\begin{figure}[tbp]\centering
\includegraphics[width=\linewidth]{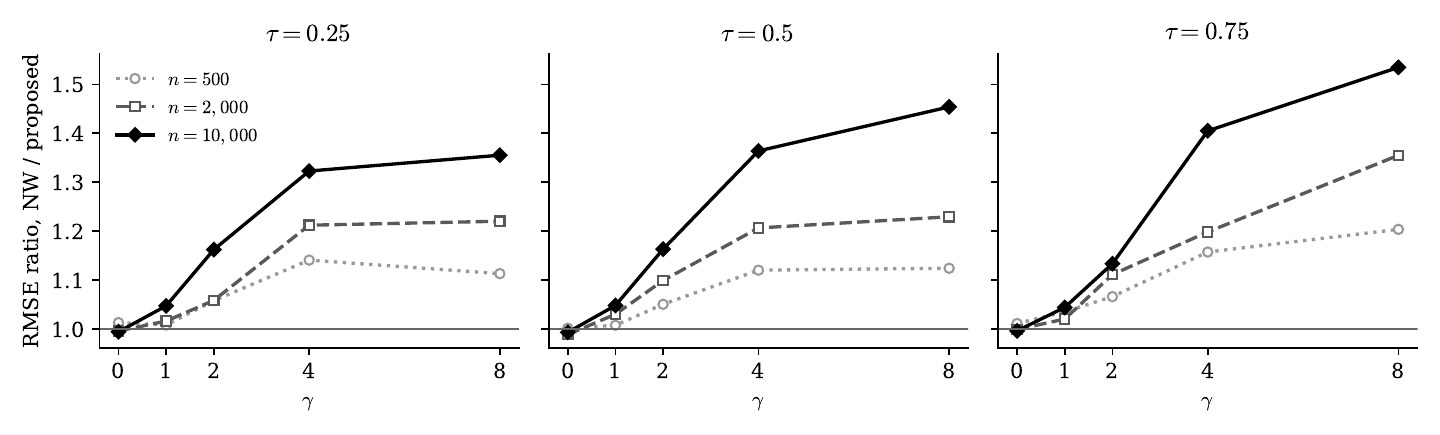}
\caption{Heterogeneous design: RMSE of $\hat\theta_{NW}$ relative to that of the proposed estimator, as a function of the parameter $\gamma$ that controls the dispersion of the CQPE (1000 replications).}\label{fig:het}
\end{figure}

First, the gain in precision depends on how much the CQPE varies across the individuals at the $\tau$-quantile, as the discussion after Theorem~\ref{thm:main} suggests. In the location-shift and location-scale designs, where it does not vary or varies little, the RMSEs of the two estimators are within 2\% of each other. In the heterogeneous design the RMSE of $\hat\theta_{NW}$ is 11--20\% larger than that of $\hat\theta$ at $n=500$, 22--36\% larger at $n=2000$ and 36--53\% larger at $n=10{,}000$. In the CPS-calibrated design it is 13--59\% larger, a 22--60\% difference in mean squared error. Figure~\ref{fig:het} shows how the gain builds up with $\gamma$ in the heterogeneous design. With $\gamma=0$ the two estimators have the same RMSE, and the ratio rises with both $\gamma$ and $n$.

\begin{figure}[tbp]\centering
\includegraphics[width=\linewidth]{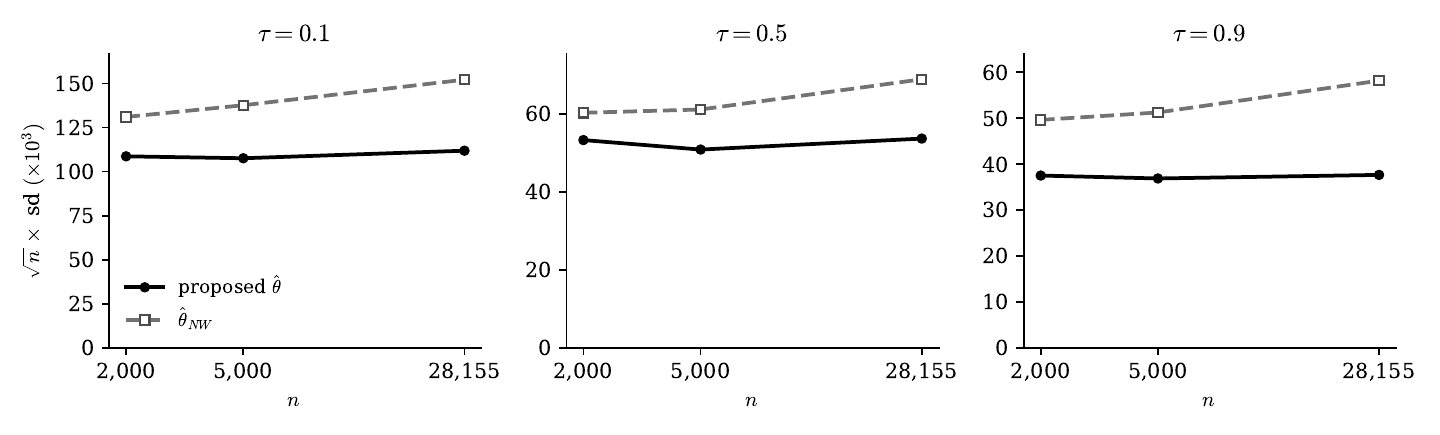}
\caption{CPS-calibrated design: $\sqrt n$ times the Monte Carlo standard deviation of the proposed estimator and of $\hat\theta_{NW}$, 1000 replications.}\label{fig:rootn}
\end{figure}

Second, the two estimators converge at different rates. In Table~\ref{tab:main}, $\sqrt n$ times the RMSE of $\hat\theta$ hardly changes with $n$ in any design, whereas for $\hat\theta_{NW}$ it rises in the heterogeneous and CPS-calibrated designs. Figure~\ref{fig:rootn} shows the same pattern for the Monte Carlo standard deviation in the CPS-calibrated design. For $\hat\theta$, it varies by at most 6\% across sample sizes, whereas for $\hat\theta_{NW}$ it rises by 14--17\% between $n=2000$ and $n=28{,}155$, as one would expect from the $\sqrt{nh}$ term.

Third, inference works well (Table~\ref{tab:boot} in Appendix~\ref{app:boot}). Intervals for $\hat\theta$ based on the influence function of Theorem~\ref{thm:main} cover the true UQPE between 92\% and 98\% of the time, and the median standard error is within 9\% of the Monte Carlo standard deviation. In the heterogeneous design, with 1000 replications, they cover between 93.8\% and 96.5\% of the time for all values of $\gamma$. The pairs bootstrap also works well for both estimators. Its intervals cover between 92\% and 96\% of the time for $\hat\theta_{NW}$ and between 91\% and 98\% for $\hat\theta$.

\section{Application to the Wage Distribution}\label{sec:app}

In this section, we apply the proposed estimator to data from
the Current Population Survey to examine the effects of potential
experience on the unconditional quantiles of the wage distribution.
We compare the point estimates and standard errors across alternative
estimation methods and assess the gains in precision afforded by
our proposed approach in an empirical setting.

We use the March 1988 Current Population Survey extract of \citet{BG2001}, distributed with \citet{KZ2008}, which contains 28,155 men aged 18--70. (See \citealp{KZ2008} for the sample definition.) 

The outcome is the log weekly wage, and the QR specification includes potential experience and its square, years of education, and indicators for African-American, SMSA residence, three regions and part-time work, totaling $d=10$. The UQPE of experience measures how the $\tau$-quantile of the unconditional log-wage distribution would change if every worker had an additional year of experience, holding the conditional quantile functions fixed. The CQPE is $c(x)'\beta(u)=\beta_{\mathrm{exp}}(u)+2\beta_{\mathrm{exp}^2/100}(u)\,\mathrm{exp}/100$, where $\beta_{\mathrm{exp}^2/100}$ denotes the coefficient on $\mathrm{exp}^2/100$. Because of the quadratic term it varies considerably across individuals, so $\sigma_\tau^2$ is large, in contrast with the designs of \citet{AGMM2024}. Experience and education are recorded in whole years, but, as is common in this literature, we treat them as continuous. Education, whose coefficient is positive at all quantiles, then moves the index smoothly, so the peak of the experience profile does not create the fold discussed in Example~\ref{ex:fail}. Table~\ref{tab:sim} in Appendix~\ref{app:mc-more} compares the smoothed design of Section~\ref{sec:mc} (Panel~A) with a design that retains the observed integer values of experience and education (Panel~B).

Our main estimates are those of the cross-fitted estimator $\hat\theta_{CF}$ with $L=5$ folds, averaged over ten random splits, together with the standard errors of Corollary~\ref{cor:var}. For comparison, we also report the full-sample $\hat\theta$, the estimator $\hat\theta_{NW}$ of \citet{AGMM2024} and RIF-OLS.

\input{tab_cps.tex}

\begin{figure}[!tb]\centering
\includegraphics[width=\linewidth]{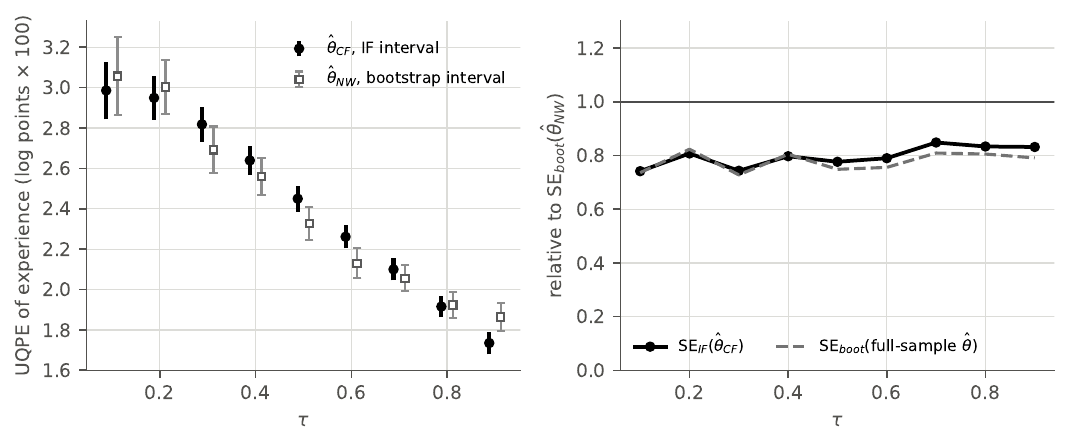}
\caption{UQPE of experience on log weekly wages, CPS 1988. Left: point estimates with 95\% confidence intervals. Right: standard errors relative to the bootstrap standard error of $\hat\theta_{NW}$.}\label{fig:cps}
\end{figure}

Table~\ref{tab:cps} and Figure~\ref{fig:cps} present the results. An additional year of experience raises the lower quantiles of wages by approximately 3\% and the upper quantiles by approximately 1.7\%. Since the effect declines across the distribution, more experience would compress the unconditional distribution of log wages. The cross-fitted and full-sample estimates differ by less than 0.1\%, and halving or doubling the bandwidth moves $\hat\theta_{CF}$ by less than 0.3\%. The standard errors are 15--26\% smaller than the pairs-bootstrap standard errors of $\hat\theta_{NW}$ ($B=200$), which \citet{AGMM2024} use for inference. In terms of variance, the reduction is 28--45\%. For the full-sample $\hat\theta$, the bootstrap standard errors are within 5\% of the influence-function ones. The RIF-OLS estimates differ noticeably at $\tau=0.1$ and between $\tau=0.3$ and $0.6$, which may reflect their reliance on a linear approximation to $\E[\mathrm{RIF}\mid X]$.

\begin{figure}[!tb]\centering
\includegraphics[width=0.65\textwidth]{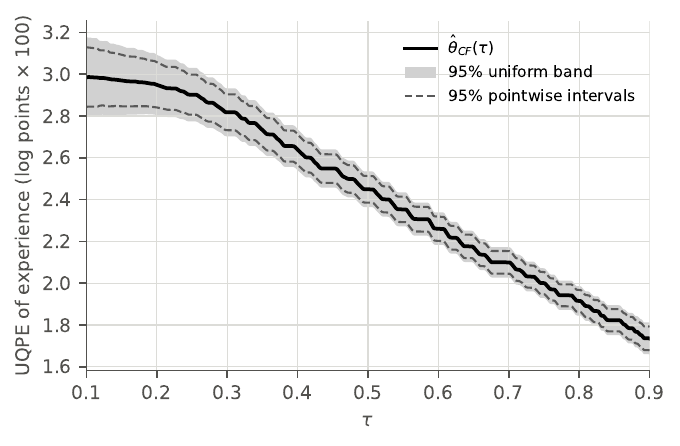}
\par
\caption{95\% uniform confidence band and pointwise intervals for the UQPE of experience on log weekly wages (1988 CPS).}${}$
\label{fig:cps_band}
\end{figure}

Figure~\ref{fig:cps_band} presents the 95\% uniform confidence band over $\tau\in[0.1,0.9]$, constructed using the multiplier procedure discussed in Section~\ref{sec:uniform} and justified by Theorem~\ref{thm:uniform-bands}. Its critical value of 2.63 makes the band about one third wider than the pointwise
confidence intervals. Nevertheless, the band excludes every constant function, as its lower limit near $\tau=0.2$ exceeds its upper limit at $\tau=0.9$.

\section{Conclusion}\label{sec:concl}
This paper develops $\sqrt{n}$-inference for the UQPE under linear quantile regression. We show that the UQPE is a smooth functional of the QR process and the covariate distribution, and that a cross-fitted estimator integrating over the conditional quantile index attains the parametric rate without altering the estimand or the underlying regression model. In contrast, the UQPE is not generally $\sqrt{n}$-estimable under distribution regression, even though the two models are equally parametric in the covariates. Our simulations demonstrate that the gains in precision increase with the heterogeneity of the matched CQPEs and that first-step estimation error can account for a substantial fraction of the
sampling variance, underscoring the importance of accounting for it in inference. In our application to the CPS, the proposed estimator yields standard errors that are 15--26\% smaller than the bootstrap standard errors of the existing kernel-regression estimator.

Our contribution owes much to the methodological advance made by \citet*{AGMM2024}. Their pioneering use of QR as an alternative to RIF regression brought a more intuitive modeling framework to the UQPE literature and opened new avenues for methodological developments. This shift in perspective allows us to exploit the structure of the QR model to attain the parametric rate. In this sense, our contribution is a direct beneficiary of the expansion of the research frontier initiated by their work.

\bibliographystyle{chicago}
\bibliography{uqpe_references}

\section*{Declaration of Generative AI Use}
During the preparation of this work, the authors used ChatGPT and Claude to assist with writing, simulations, figure preparation, and checking and refining mathematical proofs. The research question, the main methodological idea, and the econometric results are the authors' own. The authors reviewed and verified all AI-assisted material incorporated into the manuscript and take full responsibility for the content of this article.

\section*{Data Availability Statement}
The data used in the empirical application are publicly available as the \texttt{CPS1988} dataset distributed with the \texttt{AER} package for R, which accompanies \citet{KZ2008}. The package is available at \url{https://CRAN.R-project.org/package=AER}.

\newpage\appendix\section*{Appendices}

The appendices are organized into four sections. Appendix~\ref{app:proofs} collects the proofs of the pointwise theoretical results and the distribution-regression comparison. Appendix~\ref{app:uniform} develops uniform inference for the UQPE curve, including a functional central limit theorem and simultaneous
confidence bands, with proofs. Appendix~\ref{sec:examples} presents examples illustrating the role of the index-smoothness condition and the consequences of its failure. Appendix~\ref{app:mc} provides additional simulation results to investigate the finite-sample properties and robustness of the proposed estimator.

\section{Proofs}\label{app:proofs}

This appendix provides the proofs of the main results.
Uniform inference is treated separately in Appendix~\ref{app:uniform}.
\subsection{Notation and the Main Lemma}\label{app:lemmas}

Throughout, $C$ denotes a generic constant, $\|b\|_\infty\equiv\sup_{u\in\U}\|b(u)\|$, and $r_n\equiv\sqrt{\log n/n}$. We write
\[
\Delta(u)\equiv\hat\beta(u)-\beta(u),\qquad \delta_q\equiv\hat q-q,\qquad\text{and}\qquad G(b,t)\equiv\E\,g_{b,t}(X)\equiv\big(D(b,t),\,N(b,t)\big)',
\]
so that $G$ is the population counterpart of $(\hat D,\hat N)'=\Pn g_{\hat\beta,\hat q}$. The index $I_u=P'\beta(u)$ and the density-weighted moments $M_g$ are as in Section~\ref{sec:theory}. The sums over the grid in $g_{b,t}$ are written as integrals over $\U$. Section~\ref{app:grid} shows that this is harmless.

\begin{lemma}[Population expansion]\label{lem:exp}
Under Assumptions~\ref{ass:model}, \ref{ass:index} and \ref{ass:bw}, uniformly in $h\le\epsilon/2$ and in $(b,t)$ with $\|b-\beta\|_\infty+|t-q|\le r\le\epsilon/2$,
\[
G(b,t)-G(\beta,q)=\int_\U\dot G_\beta(u)'\{b(u)-\beta(u)\}\,du+\dot G_q\,(t-q)+O(r^2),
\]
where $\dot G_\beta(u)=(\dot D_\beta(u),\dot N_\beta(u))$ and $\dot G_q=(\dot D_q,\dot N_q)'$ are given by
\begin{align*}
&\dot D_\beta(u)=-\E\big[K_h'(q-I_u)\,P\big], &
&\dot N_\beta(u)=-\E\big[K_h'(q-I_u)\,P\,c(X)'\beta(u)\big]+\E\big[K_h(q-I_u)\,c(X)\big],\\
&\dot D_q=\E\int_\U K_h'(q-I_u)\,du, \quad\text{and}&
&\dot N_q=\E\int_\U K_h'(q-I_u)\,c(X)'\beta(u)\,du.
\end{align*}
\end{lemma}

\begin{proof}
For each $u$, define the function of a vector $b_0\in\mathbb R^d$ and a scalar $t$
\[
\phi_u(b_0,t)\equiv\E\big[K_h(t-P'b_0)\,\big(1,\,c(X)'b_0\big)'\big],
\]
so that $G(b,t)=\int_\U\phi_u(b(u),t)\,du$. The key step is the integration by parts
\begin{equation}\label{eq:ibp}
\E\big[K_h^{(j)}(t-P'b_0)\,g(X)\big]=\int K_h^{(j)}(t-s)\,M_g(b_0,s)\,ds=\int K_h(t-s)\,\partial_s^jM_g(b_0,s)\,ds,
\end{equation}
which moves the $j$-th derivative from the kernel to $M_g$. Every first or second derivative of $\phi_u$ with respect to $(b_0,t)$ is a finite sum of terms of the form \eqref{eq:ibp}, with $j\le2$ and $g$ a product of at most three entries of $(P,c(X))$. For $|t-q|\le\epsilon/2$ and $h\le\epsilon/2$, the kernel in \eqref{eq:ibp} vanishes outside $[q-\epsilon,q+\epsilon]$, so that only the restriction of the distribution of $P'b_0$ to this interval enters, and the integration by parts produces no boundary terms. By Assumption~\ref{ass:index}, all of these terms are bounded uniformly in $u$, in $h\le\epsilon/2$ and in $(b_0,t)\in\mathcal B_\epsilon\times[q-\epsilon/2,q+\epsilon/2]$. In particular, no negative power of $h$ appears. A second-order Taylor expansion of $\phi_u$ at $(\beta(u),q)$, integrated over $u$, gives the result with a remainder bounded by $C\int_\U(\|b(u)-\beta(u)\|^2+|t-q|^2)\,du\le Cr^2$.
\end{proof}

\subsection{Proofs of Lemma~\ref{lem:id} and Theorem~\ref{thm:main}}\label{app:thm}

\paragraph{Proof of Lemma~\ref{lem:id}.}
\emph{First equality.} Since $F_{Y|X}(p(x)'\beta(u)\mid x)=u$, we have $F_{Y|X}(q\mid x)=\xi(x)$. Differentiating $p(x)'\beta(\xi(x))=q$ with respect to $x_1$ gives
\[
\partial_{x_1}F_{Y|X}(q\mid x)=\partial_{x_1}\xi(x)=-\frac{c(x)'\beta(\xi(x))}{p(x)'\dot\beta(\xi(x))}=-f(q\mid x)\,m(x).
\]
Moreover, $f_Y(q)=\E f(q\mid X)$. The first equality then follows from $\uqpe(\tau)=-\E[\partial_{x_1}F_{Y|X}(q\mid X)]/f_Y(q)$ \citep[Corollary~1]{FFL2009}.

\emph{Second equality.} Fix $x$ and substitute $t=p(x)'\beta(u)$, so that $du=f(t\mid x)\,dt$. For any integrable $\varphi$ and $g$,
\[
\int_\U\varphi\big(p(x)'\beta(u)\big)\,g(u)\,du=\int\varphi(t)\,g(\xi_t(x))\,f(t\mid x)\,dt.
\]
Letting $\varphi$ approach $\delta(q-\cdot)$ gives $g(\xi(x))f(q\mid x)$, which is \eqref{eq:delta}. Taking expectations over $X$, $\theta$ is the ratio of $\E\int_\U\delta(q-P'\beta(u))\,c(X)'\beta(u)\,du$ to $\E\int_\U\delta(q-P'\beta(u))\,du$. Since $(X,U)$ has the product distribution, this ratio equals $\E[c(X)'\beta(U)\mid P'\beta(U)=q]$. \hfill$\square$

\paragraph{Proof of Theorem~\ref{thm:main}(b).}
We prove part (b) first and then explain the changes for part (a).

\medskip\noindent
{\emph{Step 1.}} Write $g^D_{b,t}$ and $g^N_{b,t}$ for the two components of $g_{b,t}$. Adding and subtracting terms gives
\begin{align}
\hat N-\theta\hat D&=\underbrace{\Pn\{g^N_{\beta,q}-\theta g^D_{\beta,q}\}}_{T_1}
+\underbrace{(\Pn-\mathbb P)\{(g^N-\theta g^D)_{\hat\beta,\hat q}-(g^N-\theta g^D)_{\beta,q}\}}_{T_2}\notag\\
&\quad+\underbrace{(N-\theta D)(\hat\beta,\hat q)-(N-\theta D)(\beta,q)}_{T_3}.\label{eq:dec}
\end{align}
We show that $T_1=f_Y(q)\Pn\psi^X+o_p(n^{-1/2})$, $T_2=o_p(n^{-1/2})$ and $T_3=f_Y(q)\Pn(\psi^\beta+\psi^q)+o_p(n^{-1/2})$.

\medskip\noindent
{\emph{Step 2.}} We first show that, uniformly in $x\in\X$,
\begin{equation}\label{eq:bias}
g_{\beta,q}(x)=f(q\mid x)\big(1,\,m(x)\big)'+O(h^2).
\end{equation}
Fix $x$ and change variables from $u$ to $t=p(x)'\beta(u)$, as in the proof of Lemma~\ref{lem:id} above. This gives
\[
g_{\beta,q}(x)=\int K_h(q-t)\,\varphi_x(t)\,dt,\qquad\text{where}\qquad \varphi_x(t)\equiv\big(1,\,c(x)'\beta(\xi_t(x))\big)'f(t\mid x).
\]
By Assumption~\ref{ass:model}(ii)--(iii), $t\mapsto\xi_t(x)$ is $C^3$, so $\varphi_x$ is $C^2$ on $[q-\epsilon,q+\epsilon]$ with derivatives bounded uniformly in $x$. Since $K$ is symmetric, $\int K_h(q-t)\varphi_x(t)\,dt=\varphi_x(q)+O(h^2)$, and $\varphi_x(q)=f(q\mid x)(1,m(x))'$. This argument applies to $g_{\beta,q}$ with the integral over $\U$. With the grid sum, the right-hand side of \eqref{eq:bias} acquires an additional term of order $\Delta u^2/h^2$, uniformly in $x$, which is $o(1)$ but not necessarily $O(h^2)$. Section~\ref{app:grid}(b) shows that its contribution to $T_1$, after averaging over the sample, is $O(h^2+\Delta u^2)+O_p(\Delta u^2h^{-2}n^{-1/2})=o_p(n^{-1/2})$. By \eqref{eq:bias} and Section~\ref{app:grid}(b),
\[
T_1=\Pn\big[f(q\mid X)\{m(X)-\theta\}\big]+O(h^2)+o_p(n^{-1/2})=f_Y(q)\,\Pn\psi^X+o_p(n^{-1/2}),
\]
because $\E[f(q\mid X)\{m(X)-\theta\}]=0$ by \eqref{eq:id} and $\sqrt nh^2\to0$.

\medskip\noindent
{\emph{Step 3.}} $T_2=o_p(n^{-1/2})$ by Assumption~\ref{ass:se}.

\medskip\noindent
{\emph{Step 4.}} By Assumption~\ref{ass:first}(i), $\|\Delta\|_\infty+|\delta_q|=O_p(r_n)$. Lemma~\ref{lem:exp} with $r=O_p(r_n)$ gives
\begin{equation}\label{eq:T3}
T_3=\int_\U\{\dot N_\beta(u)-\theta\dot D_\beta(u)\}'\Delta(u)\,du+(\dot N_q-\theta\dot D_q)\,\delta_q+O_p(\log n/n).
\end{equation}
For the first term, note that with $\eta_u(X)=P\{c(X)'\beta(u)-\theta\}$ as in Theorem~\ref{thm:main},
\[
\dot N_\beta(u)-\theta\dot D_\beta(u)=-\E\big[K_h'(q-I_u)\,\eta_u(X)\big]+\E\big[K_h(q-I_u)\,c(X)\big].
\]
By \eqref{eq:ibp} and Assumption~\ref{ass:index}, $\E[K_h'(q-I_u)\eta_u(X)]=\int K_h(q-s)\,\partial_sM_{\eta_u}(u,s)\,ds\to\partial_tM_{\eta_u}(u,q)$ and $\E[K_h(q-I_u)c(X)]\to M_c(u,q)$, uniformly in $u$. Hence
\[
\sup_{u\in\U}\Big\|\frac{\dot N_\beta(u)-\theta\dot D_\beta(u)}{f_Y(q)}-a(u)\Big\|\to0.
\]
Substituting the Bahadur representation of Assumption~\ref{ass:first}(ii) and using Fubini's theorem, the first term in \eqref{eq:T3} equals
\[
f_Y(q)\int_\U a(u)'J(u)^{-1}\Pn\big[P\big(u-\1\{Y\le P'\beta(u)\}\big)\big]\,du+o_p(n^{-1/2})=f_Y(q)\,\Pn\psi^\beta+o_p(n^{-1/2}).
\]
For the second term, let $\theta_h(t)\equiv N(\beta,t)/D(\beta,t)$, so that $(N-\theta D)(\beta,t)=D(\beta,t)\{\theta_h(t)-\theta\}$. Differentiating at $t=q$,
\[
\dot N_q-\theta\dot D_q=D(\beta,q)\,\theta_h'(q)+\dot D_q\{\theta_h(q)-\theta\}=f_Y(q)\,\theta'(q)+o(1).
\]
Here we used that, by the change of variables in Step~2, $N(\beta,t)$ and $D(\beta,t)$ are convolutions of $K_h$ with the $C^2$ functions $\E[f(t\mid X)\,c(X)'\beta(\xi_t(X))]$ and $f_Y(t)$, so that $\theta_h$ and $\theta_h'$ converge to $\theta$ and $\theta'$ uniformly near $q$. Combined with the Bahadur representation of the sample quantile, $\delta_q=\Pn(\tau-\1\{Y\le q\})/f_Y(q)+o_p(n^{-1/2})$, the second term in \eqref{eq:T3} equals $f_Y(q)\,\Pn\psi^q+o_p(n^{-1/2})$.

\medskip\noindent
{\emph{Step 5.}} The same arguments show that $\hat D\xrightarrow{p}f_Y(q)$. Hence
\[
\hat\theta-\theta=\frac{\hat N-\theta\hat D}{\hat D}=\Pn\psi+o_p(n^{-1/2}),
\]
and the central limit theorem completes the proof of part (b). \hfill$\square$

\paragraph{Proof of Theorem~\ref{thm:main}(a).}
Let $\mathbb P_{n,\ell}$ denote the empirical measure of fold $I_\ell$, which has $n/L$ observations, and let $\mathcal F_{-\ell}$ be the $\sigma$-field generated by the observations outside $I_\ell$. The numerator of \eqref{eq:cf} minus $\theta$ times its denominator, multiplied by $\Delta u/n$, equals
\[
T_1+\frac1L\sum_{\ell=1}^L(T_{2\ell}+T_{3\ell}),
\]
where $T_1$ is as in \eqref{eq:dec}, and $T_{2\ell}$ and $T_{3\ell}$ are defined as $T_2$ and $T_3$ with $(\Pn,\hat\beta,\hat q)$ replaced by $(\mathbb P_{n,\ell},\hat\beta_{-\ell},\hat q_{-\ell})$. If the bandwidth for fold $\ell$ is computed from the observations outside $I_\ell$, it is $\mathcal F_{-\ell}$-measurable, and the arguments below apply conditionally on $\mathcal F_{-\ell}$ on the event that it satisfies the rate conditions of Assumption~\ref{ass:bw}. In that case $T_1$ is replaced by the average over folds of its fold-specific versions, each of which is handled as in Step~2.

\emph{The term $T_{2\ell}$.} We first show that there is a $C$ such that, for all $(b,t)$ with $\|b-\beta\|_\infty+|t-q|\le r\le h$,
\begin{equation}\label{eq:cont}
\sup_{x\in\X}\|g_{b,t}(x)-g_{\beta,q}(x)\|\le C(r/h+r).
\end{equation}
Fix $x$ and write $s(u)\equiv p(x)'\beta(u)$ and $s_b(u)\equiv p(x)'b(u)$. By Assumption~\ref{ass:model}(ii), $\dot s\ge c_0>0$, and $|s_b(u)-s(u)|+|t-q|\le Cr$. For the first component of $g$, both $K_h(t-s_b(u))$ and $K_h(q-s(u))$ vanish unless $|q-s(u)|\le C(h+r)$, which happens only on a set of $u$ of length at most $C(h+r)/c_0$. On that set,
\[
\big|K_h(t-s_b(u))-K_h(q-s(u))\big|\le\sup|K_h'|\cdot Cr=Cr/h^2,
\]
and integrating over $u$ gives a bound of order $r(h+r)/h^2\le Cr/h$. The second component contains the additional factor $c(x)'b(u)$. Replacing it by $c(x)'\beta(u)$ costs at most $Cr\int K_h(t-s_b(u))\,du\le Cr$, and the remaining difference is bounded as for the first component.

Conditionally on $\mathcal F_{-\ell}$, $T_{2\ell}$ is an average of $n/L$ i.i.d.\ mean-zero terms. On the event $\|\hat\beta_{-\ell}-\beta\|_\infty+|\hat q_{-\ell}-q|\le Cr_n$, whose probability tends to one, these terms are bounded by $Cr_n/h$ by \eqref{eq:cont}. Hence
\[
\E\big[T_{2\ell}^2\mid\mathcal F_{-\ell}\big]\le\frac{CLr_n^2}{nh^2}=o(n^{-1}),
\]
because $nh^2/\log n\to\infty$.

\emph{The term $T_{3\ell}$.} By Assumption~\ref{ass:first}(iv), Step~4 applies and gives $T_{3\ell}=f_Y(q)\,\bar{\mathbb P}_{-\ell}(\psi^\beta+\psi^q)+o_p(n^{-1/2})$, where $\bar{\mathbb P}_{-\ell}$ is the empirical measure of the $n(L-1)/L$ observations outside $I_\ell$. Since each observation lies outside exactly $L-1$ folds,
\[
\frac1L\sum_{\ell=1}^L\bar{\mathbb P}_{-\ell}\varphi=\frac1L\cdot\frac{L}{n(L-1)}\sum_{\ell=1}^L\sum_{j\notin I_\ell}\varphi(Z_j)=\Pn\varphi
\]
for any $\varphi$.  The conclusion follows as in Step~5 of part~(b). \hfill$\square$

\subsection{Proof of Corollary~\ref{cor:var}}\label{app:cor}

Since $\psi$ is bounded, $\Pn(\psi-\Pn\psi)^2\xrightarrow{p}V$. By the Cauchy--Schwarz inequality it suffices to show that $\Pn(\hat\psi_i-\psi_i)^2=o_p(1)$, where $\psi_i=\psi(Y_i,X_i)$. We first note that $\hat D\xrightarrow{p}f_Y(q)$ and $\hat\theta\xrightarrow{p}\theta$ without Assumption~\ref{ass:se}. Indeed, by \eqref{eq:cont}, $\sup_x\|g_{\hat\beta,\hat q}(x)-g_{\beta,q}(x)\|=O_p(r_n/h)=o_p(1)$, and by \eqref{eq:bias}, Section~\ref{app:grid}(b) and the law of large numbers, $\Pn g_{\beta,q}\xrightarrow{p}f_Y(q)(1,\theta)'$.

\emph{The component $\hat\psi^X$.} By \eqref{eq:bias} and \eqref{eq:cont},
\[
\max_i|\hat N_i-f(q\mid X_i)m(X_i)|+\max_i|\hat D_i-f(q\mid X_i)|=O_p(h^2+\Delta u^2/h^2+r_n/h)=o_p(1).
\]
Hence $\max_i|\hat\psi^X_i-\psi^X(X_i)|=o_p(1)$.

\emph{The component $\hat\psi^\beta$.} By the quotient rule, $\hat g_k/\Delta u=\hat A(u_k)$, where
\[
\hat A(u)=\frac{1}{\hat D}\Pn\Big[-K_h'\big(\hat q-P'\hat\beta(u)\big)P\big\{c(X)'\hat\beta(u)-\hat\theta\big\}+K_h\big(\hat q-P'\hat\beta(u)\big)c(X)\Big].
\]
We compare $\hat A$ with its population counterpart $A_h(u)\equiv\{\dot N_\beta(u)-\theta\dot D_\beta(u)\}/D(\beta,q)$, which converges to $a(u)$ uniformly by Step~4 of the proof of Theorem~\ref{thm:main}. Let $\mathcal F_h$ be the class of functions $x\mapsto K_h^{(j)}(t-p(x)'b)\,w(x)$, with $j\in\{0,1\}$, $(b,t)\in\mathcal B_\epsilon\times[q-\epsilon/2,q+\epsilon/2]$, $h\le\epsilon/2$, and $w$ an entry of $P$, $c(X)$ or $Pc(X)'$. Since $\hat q\xrightarrow{p}q$, the points at which the estimator is evaluated lie in this range with probability approaching one. This is a VC-type class with envelope $Ch^{-1-j}$. Since $P'b$ has a bounded density near $q$ by Assumption~\ref{ass:index}, the variances of its members are bounded by $Ch^{-1-2j}$. A standard maximal inequality for kernel classes \citep[e.g.][]{GG2002} gives
\[
\sup_{f\in\mathcal F_h}|(\Pn-\mathbb P)f|=O_p\Big(\sqrt{\log n/(nh^3)}+\log n/(nh^2)\Big)=o_p(1).
\]
The population counterpart $\mathbb Pf$ is differentiable in $(b,t)$ with derivatives bounded uniformly in $h$, by \eqref{eq:ibp}. Hence $\sup_u\|\hat A(u)-A_h(u)\|=o_p(1)$. Moreover, since $u\mapsto P_i'\beta(u)$ has derivative at least $c_0>0$,
\[
\int_\U\big|\1\{Y_i\le P_i'\hat\beta(u)\}-\1\{Y_i\le P_i'\beta(u)\}\big|\,du\le\big|\{u:|Y_i-P_i'\beta(u)|\le C\|\Delta\|_\infty\}\big|\le Cr_n,
\]
and the corresponding grid sum is bounded by $C(r_n+\Delta u)$, because the grid may contain one additional point at each end of this set.
Together with $\sup_u\|\hat J(u)^{-1}-J(u)^{-1}\|=o_p(1)$, the boundedness of $P$, and Section~\ref{app:grid}, this gives $\max_i|\hat\psi^\beta_i-\psi^\beta_i|=o_p(1)$.

\emph{The component $\hat\psi^q$.} Similarly,
\[
\frac{\partial\hat\theta}{\partial\hat q}=\frac{1}{\hat D}\Pn\int_\U K_h'\big(\hat q-P'\hat\beta(u)\big)\big\{c(X)'\hat\beta(u)-\hat\theta\big\}\,du\ \xrightarrow{p}\ \lim_{h\to0}\frac{\dot N_q-\theta\dot D_q}{f_Y(q)}=\theta'(q).
\]
Since $\Pn|\1\{Y\le\hat q\}-\1\{Y\le q\}|=O_p(n^{-1/2})$, it follows that $\Pn(\hat\psi^q_i-\psi^q_i)^2=o_p(1)$. \hfill$\square$

\subsection{Proof of Proposition~\ref{prop:dr}}\label{app:dr}

\emph{The parameter.} In the submodel, $\partial_{x_1}F_{Y|X}(q\mid x)=-\beta_1\lambda(g(q)-x'\beta)$ and $f(q\mid x)=\lambda(g(q)-x'\beta)\,g'(q)$. The formula $\uqpe(\tau)=-\E[\partial_{x_1}F_{Y|X}(q\mid X)]/\E f(q\mid X)$ of \citet{FFL2009} gives $\theta=\beta_1/g'(q)$.

\emph{The two hypotheses.} Let $g_0$ be the interior point of $\mathcal G_s$ in the statement. Let $\kappa\in C^\infty$ be supported in $[-1,1]$ with $\kappa(0)=0$ and $\kappa'(0)=1$, let $h=n^{-1/(2s+1)}$ and, for a small constant $\varepsilon>0$,
\[
g_n(y)\equiv g_0(y)+\varepsilon h^{s+1}\kappa\big((y-q)/h\big).
\]
The $j$-th derivative of the perturbation is $\varepsilon h^{s+1-j}\kappa^{(j)}$, and the perturbation vanishes outside $[q-h,q+h]$. Its $C^{s+1}$ norm and the decrease it causes in $g'$ are therefore bounded by $C\varepsilon\le\eta$ for $\varepsilon$ small, so that $g_n\in\mathcal G_s$. Because $\kappa(0)=0$, $g_n(q)=g_0(q)$, so $F_Y(q)=\E\Lambda(g(q)-X'\beta)=\tau$ and $q$ is the $\tau$-quantile under both hypotheses. Since $g_n'(q)=g_0'(q)+\varepsilon h^s$,
\[
|\theta(P_n)-\theta(P_0)|=\frac{|\beta_1|\,\varepsilon h^s}{g_0'(q)\{g_0'(q)+\varepsilon h^s\}}\ge 2c\,n^{-s/(2s+1)}
\]
for some $c>0$ and all $n$ large.

\emph{Hellinger distance.} The conditional densities $f_j(y\mid x)=\lambda(g_j(y)-x'\beta)\,g_j'(y)$ coincide for $|y-q|>h$. For $|y-q|\le h$, compact support of $X$ and positivity of $\lambda$ give $f_0(y\mid x)\ge c_1>0$, and
\[
|f_n(y\mid x)-f_0(y\mid x)|\le\lambda(g_n(y)-x'\beta)\,|g_n'(y)-g_0'(y)|+g_0'(y)\,|\lambda(g_n(y)-x'\beta)-\lambda(g_0(y)-x'\beta)|\le C\varepsilon h^s.
\]
Hence
\[
H^2(P_n,P_0)=\E\int\big(\sqrt{f_n}-\sqrt{f_0}\big)^2dy\le\E\int\frac{(f_n-f_0)^2}{f_0}\,dy\le C\varepsilon^2h^{2s+1}=\frac{C\varepsilon^2}{n},
\]
and $H^2(P_0^{\otimes n},P_n^{\otimes n})\le nH^2(P_n,P_0)\le C\varepsilon^2\le1$ for $\varepsilon$ small. By the two-point bound of \citet[Theorem~2.2(ii)]{Tsybakov2009}, for any estimator $T_n$,
\[
\max_{P\in\{P_0,P_n\}}\Pr_P\big(|T_n-\theta(P)|\ge c\,n^{-s/(2s+1)}\big)\ge\tfrac12\big(1-\sqrt{3/4}\big)>0.
\]
Since $s/(2s+1)<1/2$, no estimator is $\sqrt n$-consistent uniformly over $\mathcal G_s$. \hfill$\square$

\subsection{Grid Sums}\label{app:grid}

Write $\int^M_\U\varphi(u)\,du\equiv\sum_k\Delta u\,\varphi(u_k)$ for the midpoint sum over the grid. The estimator and the objects $g_{b,t}$ and $G(b,t)$ are grid sums, and every step of the proofs above is carried out for $\int^M$. Since $\hat\beta$ enters only through its values at the grid points, no smoothness of $u\mapsto\hat\beta(u)$ is needed. Grid sums are compared with integrals only in the following three places.
\begin{enumerate}[label=(\alph*),leftmargin=*,itemsep=2pt]
\item For the population moments $\varphi_0(u)=\E[K_h(t-P'\beta(u))\,w_u(X)]$ with $w_u(X)\in\{1,\,c(X)'\beta(u)\}$, which define $G(\beta,t)$, differentiating twice in $u$ produces terms of the form \eqref{eq:ibp} with $j\le2$ and weights that are products of at most three entries of $(P,c(X))$ times derivatives of $\beta$. By Assumption~\ref{ass:index}, $\varphi_0''$ is therefore bounded uniformly in $h$ and in $t$ near $q$. Since the integrand vanishes near the ends of $\U$ by Assumption~\ref{ass:model}(iii), $\int^M_\U\varphi_0-\int_\U\varphi_0=O(\Delta u^2)$. For the coefficients $\varphi_1(u)=\E[K_h'(t-P'\beta(u))\,w(X)]$ of the first-step expansion, with $w$ an entry of $P$ or $Pc(X)'\beta(u)$, one derivative in $u$ is bounded uniformly in $h$ by the same argument, so that $\varphi_1$ is Lipschitz uniformly in $h$. This is all that is needed for these terms, and in particular $u\mapsto a(u)'J(u)^{-1}$ is Lipschitz.
\item For fixed $x$, $u\mapsto K_h(q-p(x)'\beta(u))$ has second derivative $O(h^{-3})$ on a set of length $O(h)$, so the error for each $x$ is $O(\Delta u^2/h^2)=o(1)$ uniformly in $x$. Hence the oracle term $\Pn g_{\beta,q}$ differs from its integral version by a term with mean $O(\Delta u^2)$, by (a), and standard deviation $O(\Delta u^2h^{-2}n^{-1/2})$. Both are $o(n^{-1/2})$, because $\Delta u=o(h)$ and $h=o(n^{-1/4})$.
\item For the Bahadur term, $u\mapsto a(u)'J(u)^{-1}p(x)\{u-\1\{y\le p(x)'\beta(u)\}\}$ has one jump, at $u=F_{Y|X}(y\mid x)$. Since $a(u)'J(u)^{-1}$ is Lipschitz by (a), its midpoint-sum error $R(y,x)$ satisfies $|R(y,x)|\le C\Delta u$ for every $(y,x)$. Moreover, $\E[R(Y,X)]=0$ exactly, because the QR score has conditional mean zero given $X$ at every $u$. Hence $\Pn R=O_p(\Delta u\,n^{-1/2})=o_p(n^{-1/2})$.
\end{enumerate}
Lemma~\ref{lem:exp} and \eqref{eq:cont} hold for grid sums with the same proofs. For \eqref{eq:bias}, the grid sum adds the term of order $\Delta u^2/h^2$ discussed in (b), whose contribution to $T_1$ is $o_p(n^{-1/2})$. In the proof of \eqref{eq:cont}, the number of grid points at which the kernels are non-zero is $O((h+r)/\Delta u)$.

\begingroup
\section{Uniform Inference for the UQPE Curve}\label{app:uniform}
This appendix establishes a functional central limit theorem and feasible simultaneous confidence bands over a fixed interval of unconditional quantile indices.

\subsection{Setup}\label{app:uniform-setup}
Let $\mathcal T=[\underline\tau,\overline\tau]\subset(0,1)$ be fixed,
$q_\tau=F_Y^{-1}(\tau)$, and
$\mathcal Q=[q_{\underline\tau},q_{\overline\tau}]$.
The symbol $x$ ranges over the support of $X$. Write
$P=p(X)\in\mathbb R^d$, $c(x)=\partial_{x_1}p(x)$,
$\xi_t(x)=F_{Y\mid X}(t\mid x)$, and
$m_t(x)=c(x)'\beta(\xi_t(x))$.
The target is $\theta_\tau=\theta(q_\tau)$, where
$\theta(t)=\mu(t)/f_Y(t)$ and
$\mu(t)=\mathbb E[f(t\mid X)m_t(X)]$. Also set
$d_\tau=f_Y(q_\tau)$.
We write $\theta'(t)$ for the derivative of $\theta$ with respect to
$t$. The results below hold uniformly in $\tau\in\mathcal T$ for
a fixed distribution of $(Y,X)$ as $n\to\infty$. All constants are
independent of $\tau$.

\begin{assumption}[Model and index smoothness]\label{ass:uniform-model}
(i) $Z_i=(Y_i,X_i)$ are i.i.d., $X_1$ is continuously distributed,
$d$ is fixed, $P$ has compact support, and $c(X)$ is bounded.
(ii) On a fixed interval $\mathcal U=[u_\ell,u_h]\subset(0,1)$,
\eqref{eq:lqr} holds with $\beta\in C^3(\mathcal U)$ and
$\inf_{x,u}p(x)'\dot\beta(u)>0$. The eigenvalues of
$J(u)=\mathbb E[PP'/(P'\dot\beta(u))]$ are bounded away from zero
uniformly in $u\in\mathcal U$.
(iii) For some $\varepsilon,\eta>0$,
$\xi_t(x)\in[u_\ell+\eta,u_h-\eta]$ for all $x$ and
$t\in\mathcal J\equiv[q_{\underline\tau}-2\varepsilon,
q_{\overline\tau}+2\varepsilon]$, and $\inf_{t\in\mathcal J}f_Y(t)>0$.
(iv) For some $\varepsilon_b>0$ and every
$v\in\mathcal B\equiv\{v\in\mathbb R^d:
\inf_{u\in\mathcal U}\|v-\beta(u)\|\le\varepsilon_b\}$, the law of
$P'v$ restricted to $\mathcal J$ has a density. For $g=1$ and
for every product $g$ of at most three entries of $(P,c(X))$,
$M_g(v,t)=\mathbb E[g(X)\mid P'v=t]f_{P'v}(t)$ is twice continuously
differentiable in $t$ on $\mathcal J$, with
$\sup_{v\in\mathcal B,\,t\in\mathcal J}|\partial_t^jM_g(v,t)|<\infty$
for $j=0,1,2$.
\end{assumption}

Write $M_g(u,t)=M_g(\beta(u),t)$, componentwise for vector or matrix
weights.
On $\mathcal J$, $f(t\mid x)=1/\{p(x)'\dot\beta(\xi_t(x))\}$.
Both $f(t\mid x)$ and $m_t(x)$ have two bounded $t$ derivatives,
uniformly in $x$. Hence $f_Y$, $\mu$, and $\theta$ are $C^2$ with
bounded derivatives near $\mathcal Q$, and $\tau\mapsto q_\tau$ is
Lipschitz on $\mathcal T$.

Use a fixed partition, chosen independently of the observations, into
$L\ge2$ equal folds $I_1,\ldots,I_L$, with $L$ fixed; for simplicity,
$n/L$ is an integer. Let $\mathbb P_{n,\ell}$ and $\mathbb P_{-\ell}$
be the empirical measures of $I_\ell$ and its complement.
All first-step estimates used in fold $\ell$ are measurable with
respect to the observations outside $I_\ell$.

Let $r_n=(\log n/n)^{1/2}$ and
$\zeta_u(Y,X)=J(u)^{-1}P\{u-\mathbf1(Y\le P'\beta(u))\}$.

\begin{assumption}[First step]\label{ass:uniform-first}
(i) Jointly over the $L$ folds,
$\sup_{u\in\mathcal U}\|\widehat\beta_{-\ell}(u)-\beta(u)\|=O_p(r_n)$ and
\[
 \sup_{u\in\mathcal U}
 \|\widehat\beta_{-\ell}(u)-\beta(u)-\mathbb P_{-\ell}\zeta_u\|
 =o_p(n^{-1/2}).
\]
(ii) The full-sample QR fit used for variance estimation satisfies
$\sup_{u\in\mathcal U}\|\hat\beta(u)-\beta(u)\|=O_p(r_n)$.
\end{assumption}

\begin{assumption}[Kernel, bandwidth and grid]\label{ass:uniform-tuning}
(i) $K$ is a symmetric, twice continuously differentiable probability
density supported on $[-1,1]$, and $K_h(v)=K(v/h)/h$.
(ii) Let $\bar h_n=n^{-a}$, $1/4<a<1/3$. For some
$0<c_h<C_h<\infty$,
$\Pr\{c_h\bar h_n\le h_\ell\le C_h\bar h_n\text{ for all }\ell\}\to1$.
Each $h_\ell$ is measurable with respect to the training sample
and is common to all $\tau\in\mathcal T$.
(iii) All folds use the same midpoint grid
$u_k=u_\ell+(k-\tfrac12)\Delta_n$, $k=1,\ldots,M_n$,
where $\Delta_n=(u_h-u_\ell)/M_n\asymp n^{-b}$ for some $b>a$.
\end{assumption}

These sufficient rates hold, for example, at $a=0.30$ and $b=0.40$.
The upper bound $a<1/3$ is convenient for the derivative estimates in
feasible inference; asymptotic linearity below only needs $a<1/2$.
In particular,
\begin{equation}\label{eq:uniform-rates}
 \sqrt n\,\bar h_n^2\to0,\quad
 \frac{\log n}{\sqrt n\,\bar h_n}\to0,\quad
 \sqrt n\,\Delta_n^2\to0,\quad\text{and}\quad
 (\Delta_n/\bar h_n)^2\sqrt{\log n}\to0.
\end{equation}

For the full sample or a training sample $A$, let
$F_A(t)=|A|^{-1}\sum_{i\in A}\mathbf1(Y_i\le t)$ and use
$\hat q_{A,\tau}=\inf\{t:F_A(t)\ge\tau\}
=Y_{A,(\lceil|A|\tau\rceil)}$, where $Y_{A,(j)}$ is the $j$th order
statistic in $A$. Put $\chi_\tau(y)=\{\tau-\mathbf1(y\le q_\tau)\}/d_\tau$.
Under Assumption~\ref{ass:uniform-model}, jointly for the full sample
and the $L$ training samples,
\[
 \sup_{\tau\in\mathcal T}|\hat q_{A,\tau}-q_\tau|=O_p(n^{-1/2}),
 \qquad
 \sup_{\tau\in\mathcal T}
 |\hat q_{A,\tau}-q_\tau-\mathbb P_A\chi_\tau|=o_p(n^{-1/2}).
\]
The first bound follows from $\|F_A-F_Y\|_\infty=O_p(n^{-1/2})$
and $\inf_{\mathcal J}f_Y>0$. With probability approaching one there
are no ties at the sample quantiles, so
$F_A(\hat q_{A,\tau})=\tau+O(n^{-1})$ uniformly. A Taylor expansion
of $F_Y$ and asymptotic equicontinuity of the empirical process
of half-lines \citep{VdVW1996} give
\[
 \tau=F_A(q_\tau)+d_\tau(\hat q_{A,\tau}-q_\tau)+o_p(n^{-1/2})
\]
uniformly in $\tau$, proving the second bound.

For $b$ on the grid, let
$
 g_{b,t,h,\Delta}(x)=\Delta_n\sum_{k=1}^{M_n}
 K_h\{t-p(x)'b(u_k)\}\big(1,c(x)'b(u_k)\big)'$.
The cross-fitted moments and estimator are
\[
 (\hat D_{CF,\tau},\hat N_{CF,\tau})'
 =\frac1L\sum_{\ell=1}^L\mathbb P_{n,\ell}
 g_{\widehat\beta_{-\ell},\widehat q_{-\ell,\tau},h_\ell,\Delta}
 \qquad\text{and}\qquad
 \hat\theta_{CF}(\tau)=\frac{\hat N_{CF,\tau}}{\hat D_{CF,\tau}}.
\]
The factors $\Delta_n$ cancel in the ratio.

\subsection[Uniform Asymptotic Linearity]{Uniform Asymptotic Linearity}\label{app:uniform-alr}
Define $\eta_{\tau,u}(X)=P\{c(X)'\beta(u)-\theta_\tau\}$ and
$\psi_\tau=\psi_\tau^X+\psi_\tau^\beta+\psi_\tau^q$, where
\begin{align*}
 a_\tau(u)&=
 \frac{-\partial_tM_{\eta_{\tau,u}}(u,q_\tau)+M_c(u,q_\tau)}{d_\tau},
 &\psi_\tau^X(X)&=
 \frac{f(q_\tau\mid X)\{m_{q_\tau}(X)-\theta_\tau\}}{d_\tau},\\*
 \psi_\tau^\beta(Y,X)&=
 \int_{\mathcal U}a_\tau(u)'\zeta_u(Y,X)\,du,
 &\text{and}\qquad\psi_\tau^q(Y)&=\theta'(q_\tau)\chi_\tau(Y).
\end{align*}
In $\partial_tM_{\eta_{\tau,u}}(u,q_\tau)$, $\theta_\tau$ is held
fixed during partial differentiation. Equivalently,
$a_\tau(u)=a(q_\tau,u)$, where
\begin{equation}\label{eq:uniform-a-explicit}
 a(t,u)=\frac{-\partial_t M_{Pc'}(u,t)\beta(u)
                +\theta(t)\partial_t M_P(u,t)+M_c(u,t)}{f_Y(t)},
\end{equation}
and $M_{Pc'}$ is a $d\times d$ matrix of density-weighted moments.

\begin{theorem}[Uniform asymptotic linearity and Gaussian limit]
\label{thm:uniform-alr}
Under Assumptions~\ref{ass:uniform-model}--\ref{ass:uniform-tuning},
\[
 \sup_{\tau\in\mathcal T}
 \left|\sqrt n(\hat\theta_{CF}(\tau)-\theta_\tau)
       -\frac1{\sqrt n}\sum_{i=1}^n\psi_\tau(Z_i)\right|
 \xrightarrow{p}0.
\]
Moreover, $\mathbb E\psi_\tau=0$ for every $\tau$, and
\[
 \sqrt n(\hat\theta_{CF}-\theta_\cdot)
 \rightsquigarrow\mathbb G
 \quad\text{in }\ell^\infty(\mathcal T),
 \qquad\text{where}\qquad
 \mathbb E[\mathbb G(\tau)\mathbb G(s)]
       =\mathbb E[\psi_\tau(Z)\psi_s(Z)].
\]
The centered Gaussian limit has a version with continuous sample paths.
\end{theorem}

In the proof of Theorem~\ref{thm:uniform-alr} we use the following
inequality to bound the grid error and the term corresponding to
$T_2$ in \eqref{eq:dec}.

\begin{lemma}[A maximal inequality]\label{lem:uniform-net}
Let $m_n\asymp n$ and let $\{f_v:v\in\Theta_n\}$ be a class indexed
by a subset of a fixed bounded rectangle in $\mathbb R^r$, with $r$
fixed. For a fixed $C_0$, suppose $L_n,e_n\le n^{C_0}$,
$\sup_v\|f_v\|_\infty\le e_n$, and
$\|f_v-f_w\|_\infty\le L_n\|v-w\|$.
For an empirical measure of $m_n$ i.i.d.
observations,
\[
 \sup_{v\in\Theta_n}|(\mathbb P_{m_n}-\mathbb P)f_v|
 =O_p\!\left(e_n\sqrt{\frac{\log n}{n}}+n^{-2}\right).
\]
The bound also holds conditionally on the training sample
if the class is then fixed, the evaluation observations are i.i.d.\
with law $\mathbb P$, and the same bounds hold.
\end{lemma}

\begin{proof}
Choose a net of mesh $n^{-3}/(1+L_n)$ in $\Theta_n$ with polynomial
cardinality. The error in the centered averages is at most $Cn^{-3}$.
Since $|f_v|\le e_n$, Bernstein's inequality
and a union bound give $O_p(e_n\sqrt{\log n/n})$ on the net.
The same argument applies conditionally on the training sample.
\end{proof}

Lemmas~\ref{lem:uniform-oracle} and~\ref{lem:uniform-population}
are stated under Assumptions~\ref{ass:uniform-model} and~\ref{ass:uniform-tuning}.

\begin{lemma}[Oracle approximation]\label{lem:uniform-oracle}
Set $h_-=c_h\bar h_n$, $h_+=C_h\bar h_n$, and
$\mathcal J_0=[q_{\underline\tau}-\varepsilon,
q_{\overline\tau}+\varepsilon]$. Define
\[
 g^I_{\beta,t,h}(x)
   =\int_{\mathcal U}K_h\{t-p(x)'\beta(u)\}
          (1,c(x)'\beta(u))'\,du,
\]
and write $H_t(x)=f(t\mid x)(1,m_t(x))'$ and
$R_{t,h}(x)=g_{\beta,t,h,\Delta}(x)-g^I_{\beta,t,h}(x)$.
Uniformly over $t\in\mathcal J_0$ and $h\in[h_-,h_+]$,
\begin{align}
 &\|g^I_{\beta,t,h}-H_t\|_\infty\le Ch^2,
       \label{eq:uniform-int-bias}\\
 &\|R_{t,h}\|_\infty\le C\Delta_n^2h^{-2}
 \qquad\text{and}\qquad
 \|\mathbb P R_{t,h}\|\le C\Delta_n^2.
       \label{eq:uniform-grid-bounds}
\end{align}
The class $\{R_{t,h}\}$ is Lipschitz in $(t,h)$ with constant at
most $C h_-^{-2}$. For every evaluation fold,
\[
 \sup_{t\in\mathcal J_0,\,h\in[h_-,h_+]}
 \sqrt n\,\|(\mathbb P_{n,\ell}-\mathbb P)R_{t,h}\|
 =O_p\!\left\{(\Delta_n/h_-)^2\sqrt{\log n}+n^{-3/2}\right\}
 =o_p(1).
\]
Consequently,
\begin{equation}\label{eq:uniform-oracle}
 \sup_{\tau\in\mathcal T,\,h\in[h_-,h_+]}
 \sqrt n\,\left\|
 \mathbb P_{n,\ell}g_{\beta,q_\tau,h,\Delta}
       -\mathbb P_{n,\ell}H_{q_\tau}\right\|=o_p(1).
\end{equation}
\end{lemma}

\begin{proof}
The proof of \eqref{eq:bias} gives \eqref{eq:uniform-int-bias}
uniformly since $[t-h,t+h]\subset\mathcal J$ for large $n$.
As in Appendix~\ref{app:grid}(b), each integrand has second $u$-derivative
$O(h^{-3})$ on a set of length $O(h)$ and zero elsewhere,
giving $\|R_{t,h}\|_\infty\le C(\Delta_n/h)^2$.
For the mean, integration by parts as in \eqref{eq:ibp} gives
\begin{equation}\label{eq:uniform-ibp}
 \mathbb E[K_h^{(j)}(t-P'v)g(X)]
   =\int K_h(t-s)\partial_s^jM_g(v,s)\,ds,
       \qquad j=0,1,2.
\end{equation}
The second $u$-derivative of the expected integrand is therefore
bounded uniformly by Assumption~\ref{ass:uniform-model}, as in
Appendix~\ref{app:grid}(a). This proves \eqref{eq:uniform-grid-bounds}.
Since $\|K_h'\|_\infty+\|\partial_h K_h\|_\infty\le Ch^{-2}$,
$R_{t,h}$ has Lipschitz constant $Ch_-^{-2}$, so that
Lemma~\ref{lem:uniform-net} applies with envelope $C(\Delta_n/h_-)^2$.
Together with \eqref{eq:uniform-rates}, this gives \eqref{eq:uniform-oracle}.
\end{proof}

\begin{lemma}[Population expansion]\label{lem:uniform-population}
\begin{samepage}
Let $\mathcal H_{\tau,h,\Delta}(b,t)
=\mathbb P\{g^N_{b,t,h,\Delta}-\theta_\tau g^D_{b,t,h,\Delta}\}$.
For small $r$, uniformly over $\tau\in\mathcal T$,
$h\in[h_-,h_+]$, and
$\|b-\beta\|_{\infty,\{u_k\}}+|t-q_\tau|\le r$,
\begin{align}
 \mathcal H_{\tau,h,\Delta}(b,t)
       -\mathcal H_{\tau,h,\Delta}(\beta,q_\tau)
 =
 \Delta_n\sum_k B_{h,\tau}(u_k)'\{b(u_k)-\beta(u_k)\}
       +C_{h,\tau,\Delta}(t-q_\tau)+O(r^2),
       \label{eq:uniform-pop-exp}
\end{align}
\end{samepage}
where
\begin{align*}
 B_{h,\tau}(u)
 &=-\mathbb E[K_h'(q_\tau-P'\beta(u))\eta_{\tau,u}(X)]
       +\mathbb E[K_h(q_\tau-P'\beta(u))c(X)] \qquad\text{and}\\
 C_{h,\tau,\Delta}
 &=\Delta_n\sum_k\mathbb E\!\left[
 K_h'(q_\tau-P'\beta(u_k))\{c(X)'\beta(u_k)-\theta_\tau\}
 \right].
\end{align*}
These coefficients satisfy
\begin{equation}\label{eq:uniform-coeff-bounds}
 \sup_{\tau,u}\|B_{h,\tau}(u)-d_\tau a_\tau(u)\|\le Ch
 \quad\text{and}\quad
 \sup_\tau|C_{h,\tau,\Delta}-d_\tau\theta'(q_\tau)|
       \le C(h+\Delta_n).
\end{equation}
The functions $a_\tau(u)'J(u)^{-1}$ are uniformly bounded and
Lipschitz in $u$ and in $\tau$. If
\[
 E_\tau(Z)=\Delta_n\sum_k a_\tau(u_k)'\zeta_{u_k}(Z)
             -\int_{\mathcal U}a_\tau(u)'\zeta_u(Z)\,du,
\]
then $\|E_\tau\|_\infty\le C\Delta_n$,
$\mathbb E E_\tau=0$, and
\begin{equation}\label{eq:uniform-score-grid}
 \sup_{\tau\in\mathcal T}\sqrt n\,
          |\mathbb P_{-\ell}E_\tau|
 =O_p(\Delta_n\sqrt{\log n}+n^{-3/2})=o_p(1).
\end{equation}
\end{lemma}

\begin{proof}
Expand $\mathbb E[K_h(t-P'v)\{c(X)'v-\theta_\tau\}]$ at
$(\beta(u_k),q_\tau)$ as in Lemma~\ref{lem:exp}.
The Hessian is uniformly bounded by \eqref{eq:uniform-ibp}, so
summing over $k$ gives \eqref{eq:uniform-pop-exp}.

By \eqref{eq:uniform-ibp}, $B_{h,\tau}(u)$ averages the Lipschitz
function $-\partial_t M_{\eta_{\tau,u}}(u,t)+M_c(u,t)$ about $q_\tau$,
giving the first bound in \eqref{eq:uniform-coeff-bounds}.
Differentiating in $u$ and applying \eqref{eq:uniform-ibp} again
bounds the derivatives of $B_{h,\tau}$ and of the summand in
$C_{h,\tau,\Delta}$ uniformly. The midpoint error is thus $O(\Delta_n)$.
Changing variables as in the proof of \eqref{eq:bias} and integrating by parts gives
\[
 C_{h,\tau,\Delta}
 =\int K_h(q_\tau-t)\{\mu'(t)-\theta_\tau f_Y'(t)\}\,dt
     +O(\Delta_n)
 =d_\tau\theta'(q_\tau)+O(h+\Delta_n),
\]
since $\mu'$ and $f_Y'$ are Lipschitz.

The Lipschitz bound in $u$ passes to the limit $d_\tau a_\tau(u)$.
The bound in $\tau$ follows from \eqref{eq:uniform-a-explicit},
and $J^{-1}$ has bounded derivative. As in Appendix~\ref{app:grid}(c),
$\|E_\tau\|_\infty\le C\Delta_n$ by bounded variation and
$\mathbb P E_\tau=0$ by the score condition.
Since $E_\tau$ is Lipschitz in $\tau$, Lemma~\ref{lem:uniform-net}
gives~\eqref{eq:uniform-score-grid}.
\end{proof}

The grid version of \eqref{eq:cont} holds uniformly in
$s\in\mathcal Q$ and $h\in[h_-,h_+]$. For
$\|b-\beta\|_{\infty,\{u_k\}}+|t-s|\le r\le h$,
\begin{equation}\label{eq:uniform-cont}
 \|g_{b,t,h,\Delta}-g_{\beta,s,h,\Delta}\|_\infty
       \le C(r/h+r)\le Cr/h.
\end{equation}

Indeed, at most $C(h+r)/\Delta_n+2$ grid points contribute to either
sum, uniformly in $x$ and $s$, as in Appendix~\ref{app:grid}.

\begin{lemma}[Donsker property]\label{lem:uniform-donsker}
Under Assumption~\ref{ass:uniform-model}, $\E[\psi_\tau(Z)]=0$ for every
$\tau\in\mathcal T$. The class
$\mathcal F=\{\psi_\tau:\tau\in\mathcal T\}$ has a bounded envelope
and is $\mathbb P$-Donsker. Its centered Gaussian limit $\mathbb G$
has covariance function $\Gamma(s,\tau)=\E[\psi_s(Z)\psi_\tau(Z)]$
and admits a version with continuous sample paths. Moreover,
$\tau\mapsto\Gamma(\tau,\tau)$ is Lipschitz on $\mathcal T$.
\end{lemma}

\begin{proof}
By Assumption~\ref{ass:uniform-model} and \eqref{eq:uniform-a-explicit},
$\psi_\tau^X$, $\psi_\tau^\beta$ and $\theta'(q_\tau)/d_\tau$
are uniformly bounded and Lipschitz in $\tau$. Hence $\psi_\tau$
is bounded and
\begin{equation*}
 |\psi_\tau(z)-\psi_s(z)|
 \le C|\tau-s|+C\1\{q_s<y\le q_\tau\},\qquad s\le\tau.
\end{equation*}
Since $\Pr(q_s<Y\le q_\tau)=\tau-s$, this implies
\begin{equation}\label{eq:uniform-psi-metrics}
 \E|\psi_\tau-\psi_s|\le C|\tau-s|
 \qquad\text{and}\qquad
 \E(\psi_\tau-\psi_s)^2\le C|\tau-s|.
\end{equation}

On $[s,s+\delta]\subset\mathcal T$, brackets about $\psi_s$
with half-width $C\delta+C\1\{q_s<y\le q_{s+\delta}\}$ have
$L^2(\mathbb P)$ width $O(\sqrt\delta)$. Thus
$N_{[]}(\varepsilon,\mathcal F,L^2(\mathbb P))\le C\varepsilon^{-2}$.
Right continuity gives pointwise measurability, so the bracketing
theorem of \citet{VdVW1996} applies. Each component has mean zero
by the definitions of $\theta_\tau$ and $q_\tau$ and the QR score condition.

By \eqref{eq:uniform-psi-metrics}, boundedness gives the Lipschitz
bound for $\Gamma(\tau,\tau)$, and Gaussianity gives
$\E|\mathbb G(\tau)-\mathbb G(s)|^4\le C|\tau-s|^2$.
Kolmogorov's theorem gives a continuous version.
\end{proof}

\begin{proof}[Proof of Theorem~\ref{thm:uniform-alr}]
We use the decomposition \eqref{eq:dec} for each fold $I_\ell$.
Write $T_{j\ell,\tau}$, $j=1,2,3$, for the three terms evaluated at
$(q_\tau,\theta_\tau)$ with $\mathbb P_{n,\ell}$, the training estimates,
$h_\ell$ and the common grid. The oracle and population bounds hold
uniformly in $h$.

\bigskip\noindent
\emph{The term $T_{1\ell,\tau}$.} By Lemma~\ref{lem:uniform-oracle},
$T_{1\ell,\tau}=d_\tau\mathbb P_{n,\ell}\psi_\tau^X+o_p(n^{-1/2})$
uniformly in $\tau$.

\bigskip\noindent
\emph{The term $T_{2\ell,\tau}$.}
Conditionally on the observations outside $I_\ell$,
$b=\widehat\beta_{-\ell}$ and $h=h_\ell$ are fixed.
By the quantile bound in Appendix~\ref{app:uniform-setup}
and Assumptions~\ref{ass:uniform-first}(i) and~\ref{ass:uniform-tuning}(ii),
it suffices to work on
$\|b-\beta\|_\infty+\sup_\tau|\widehat q_{-\ell,\tau}-q_\tau|\le Ar_n$
and $h\in[h_-,h_+]$ for arbitrarily large fixed $A$. Write
\[
 F_{s,d}=g_{b,s+d,h,\Delta}-g_{\beta,s,h,\Delta},
 \qquad s\in\mathcal Q,\quad |d|\le Ar_n.
\]
Since $2Ar_n\le h_-$ eventually, \eqref{eq:uniform-cont} gives
the envelope $C_A r_n/h_-$. The Lipschitz constant in $(s,d)$ is
at most $C_A h_-^{-2}$ since $\|K_h'\|_\infty\le Ch^{-2}$.
Applying Lemma~\ref{lem:uniform-net} conditionally gives
\[
 \sup_{s,d}\sqrt n\,\|(\mathbb P_{n,\ell}-\mathbb P)F_{s,d}\|
 =O_p\!\left(\frac{r_n}{h_-}\sqrt{\log n}+n^{-3/2}\right)=o_p(1)
\]
by \eqref{eq:uniform-rates}. Taking $s=q_\tau$ and
$d=\widehat q_{-\ell,\tau}-q_\tau$ and using boundedness of $\theta_\tau$
gives $\sup_\tau|T_{2\ell,\tau}|=o_p(n^{-1/2})$.

\bigskip\noindent
\emph{The term $T_{3\ell,\tau}$.}
Lemma~\ref{lem:uniform-population} gives a uniform
Taylor remainder $O_p(r_n^2)=o_p(n^{-1/2})$.
Replacing its coefficients according to \eqref{eq:uniform-coeff-bounds}
costs at most $O_p\{(h_++\Delta_n)r_n\}=o_p(n^{-1/2})$.
The uniform first-step expansions then give
\begin{align*}
 T_{3\ell,\tau}
 =d_\tau\mathbb P_{-\ell}
   \left\{\Delta_n\sum_k a_\tau(u_k)'\zeta_{u_k}
                            +\psi_\tau^q\right\}+o_p(n^{-1/2})
 =d_\tau\mathbb P_{-\ell}
                 (\psi_\tau^\beta+\psi_\tau^q)+o_p(n^{-1/2}),
\end{align*}

uniformly in $\tau$, where the last equality follows from
\eqref{eq:uniform-score-grid}.

\bigskip\noindent
\emph{Conclusion.} Averaging over folds as in the proof of
Theorem~\ref{thm:main}(a) gives
\begin{equation}\label{eq:uniform-numerator-alr}
 \sup_{\tau\in\mathcal T}
 \left|\hat N_{CF,\tau}-\theta_\tau\hat D_{CF,\tau}
                       -d_\tau\mathbb P_n\psi_\tau\right|
       =o_p(n^{-1/2}).
\end{equation}

Similarly, \eqref{eq:uniform-cont} and
Lemmas~\ref{lem:uniform-net} and~\ref{lem:uniform-oracle} give
$\sup_\tau|\hat D_{CF,\tau}-d_\tau|=o_p(1)$.
Since $\inf_\tau d_\tau>0$, the uniform expansion for the ratio
follows from \eqref{eq:uniform-numerator-alr} and
Lemma~\ref{lem:uniform-donsker}. The same lemma gives the Gaussian limit.
\end{proof}

\begin{corollary}[Full-sample estimator]\label{cor:uniform-fullsample}
Suppose Assumptions~\ref{ass:uniform-model}--\ref{ass:uniform-tuning}
hold and let $h$ be a common bandwidth satisfying
$\Pr(h_-\le h\le h_+)\to1$.
If, in addition, the full-sample QR estimator satisfies
\[
 \sup_{u\in\mathcal U}
 \|\hat\beta(u)-\beta(u)-\mathbb P_n\zeta_u\|=o_p(n^{-1/2})
\]
and
\begin{equation}\label{eq:uniform-se}
 \sup_{\tau\in\mathcal T}\sqrt n\,
 \left\|(\mathbb P_n-\mathbb P)
    \{g_{\widehat\beta,\widehat q_\tau,h,\Delta}
                     -g_{\beta,q_\tau,h,\Delta}\}\right\|=o_p(1),
\end{equation}
then the full-sample ratio has the same uniform asymptotic expansion
and Gaussian limit as in Theorem~\ref{thm:uniform-alr}.
\end{corollary}

\begin{proof}
For $T_1$ and $T_3$, the proof of Theorem~\ref{thm:uniform-alr}
applies with $\mathbb P_n$ in place of $\mathbb P_{n,\ell}$ and
$\mathbb P_{-\ell}$. The bound for $T_2$ follows directly from
\eqref{eq:uniform-se}.
\end{proof}

The pointwise stochastic equicontinuity condition in the main text
does not imply \eqref{eq:uniform-se}. 
We use this additional condition only for the
full-sample point estimator.

\subsection[Feasible Multiplier Inference]{Feasible Multiplier Inference}\label{app:uniform-bootstrap}
Write $\psi_\tau=\psi^X_\tau+\psi^\beta_\tau+\psi^q_\tau$ and
$\sigma^2(\tau)=\mathbb E\psi_\tau(Z)^2$. 
For variance estimation and resampling we use
full-sample auxiliary estimates even when the point estimator is
cross-fitted. We compute $\hat\beta(u_k)$, $\hat J(u_k)$ and $h$
once and hold them fixed as $\tau$ varies. The bandwidth $h$ may
depend on the full sample and satisfies $\Pr(h_-\le h\le h_+)\to1$.
Write $g_{b,t}=g_{b,t,h,\Delta}$ and $\hat q_\tau=Y_{(\lceil n\tau\rceil)}$.
Define
\[
 \begin{pmatrix}\hat D_i(\tau)\\\hat N_i(\tau)\end{pmatrix}
 =\Delta_n\sum_k K_h\{\hat q_\tau-P_i'\hat\beta(u_k)\}
    \begin{pmatrix}1\\c(X_i)'\hat\beta(u_k)\end{pmatrix}
 \qquad\text{and}\qquad
 \hat\theta^a_\tau=\frac{\hat N_\tau}{\hat D_\tau},
\]
where $\hat D_\tau=n^{-1}\sum_i\hat D_i(\tau)$ and
$\hat N_\tau=n^{-1}\sum_i\hat N_i(\tau)$. The superscript $a$ identifies
the auxiliary full-sample ratio used for the influence functions; it need
not be the reported point estimator. Holding the remaining inputs fixed,
write $\hat g_k(\tau)\equiv\partial\hat\theta^a_\tau/
\partial\hat\beta(u_k)=\Delta_n\hat A_\tau(u_k)$, where
\begin{align*}
 \hat D_\tau\hat A_\tau(u)
  &=-\mathbb P_n\!\left[
    K_h'(\hat q_\tau-P'\hat\beta(u))P
               \{c(X)'\hat\beta(u)-\hat\theta^a_\tau\}\right]\\
  &\quad+\mathbb P_n\!\left[K_h(\hat q_\tau-P'\hat\beta(u))c(X)\right]\\
 \text{and}\qquad\hat B_\tau
  &\equiv\frac{\partial\hat\theta^a_\tau}{\partial\hat q_\tau}
     =\frac{\Delta_n}{\hat D_\tau}\sum_k\mathbb P_n\!\left[
       K_h'(\hat q_\tau-P'\hat\beta(u_k))
                  \{c(X)'\hat\beta(u_k)-\hat\theta^a_\tau\}\right].
\end{align*}
The estimated influence function is
$\hat\psi_i(\tau)=\hat\psi_i^X(\tau)+\hat\psi_i^\beta(\tau)+\hat\psi_i^q(\tau)$,
where $\hat\psi_i^X(\tau)=\{\hat N_i(\tau)-\hat\theta^a_\tau
\hat D_i(\tau)\}/\hat D_\tau$,
$\hat\psi_i^q(\tau)=(\hat B_\tau/\hat D_\tau)
\{\tau-\mathbf1(Y_i\le\hat q_\tau)\}$, and
\[
 \hat\psi_i^\beta(\tau)
   =\Delta_n\sum_k\hat A_\tau(u_k)'\hat J(u_k)^{-1}P_i
         \{u_k-\mathbf1(Y_i\le P_i'\hat\beta(u_k))\}.
\]
Finally, define $\bar{\hat\psi}_\tau=n^{-1}\sum_i\hat\psi_i(\tau)$ and
$\hat\sigma^2(\tau)=n^{-1}\sum_i
\{\hat\psi_i(\tau)-\bar{\hat\psi}_\tau\}^2$.

\begin{assumption}[Variance estimation]\label{ass:uniform-inference}
(i) $\sup_{u\in\mathcal U}\|\hat J(u)-J(u)\|=o_p(1)$.
(ii) $\inf_{\tau\in\mathcal T}\sigma^2(\tau)>0$.
\end{assumption}

For the auxiliary QR fit, the rate in Assumption~\ref{ass:uniform-first}(ii)
suffices.

\begin{lemma}[Influence function estimation]\label{lem:uniform-if-plugin}
Let $r_n=\sqrt{\log n/n}$ and $j_n=\sup_u\|\hat J(u)-J(u)\|$.
Under Assumptions~\ref{ass:uniform-model}--\ref{ass:uniform-tuning}
and~\ref{ass:uniform-inference}(i), use the common auxiliary fit and define
\[
 v_n=\sqrt{\frac{\log n}{nh^3}}+\frac{\log n}{nh^2}
 \qquad\text{and}\qquad
 B_n=h+\left(\frac{\Delta_n}{h}\right)^2
            +\frac{r_n}{h}+v_n+\Delta_n.
\]
Then
\begin{equation}\label{eq:uniform-if-l2}
 e_n\equiv\sup_{\tau\in\mathcal T}
 \left[\frac1n\sum_{i=1}^n
       \{\hat\psi_i(\tau)-\psi_\tau(Z_i)\}^2\right]^{1/2}
 =O_p(B_n+n^{-1/4})+O_p(j_n).
\end{equation}
Consequently, $e_n=o_p(1)$ and
\[
 \sup_{s,t\in\mathcal T}
 \left|\frac1n\sum_{i=1}^n
  \{\hat\psi_i(s)-\bar{\hat\psi}_s\}
  \{\hat\psi_i(t)-\bar{\hat\psi}_t\}
       -\mathbb E[\psi_s(Z)\psi_t(Z)]\right|=o_p(1).
\]
In particular, $\sup_\tau|\hat\sigma^2(\tau)-\sigma^2(\tau)|=o_p(1)$.
\end{lemma}

\begin{proof}
All bounds are uniform over $\tau\in\mathcal T$ and the compact
neighborhoods in the assumptions.
Combining \eqref{eq:uniform-int-bias}, \eqref{eq:uniform-grid-bounds}
and \eqref{eq:uniform-cont} with Assumption~\ref{ass:uniform-first}(ii)
and the sample quantile bound in Appendix~\ref{app:uniform-setup} gives
\[
 \sup_{\tau,x}
 \|g_{\hat\beta,\hat q_\tau}(x)-H_{q_\tau}(x)\|
 =O_p\{h^2+(\Delta_n/h)^2+r_n/h\}.
\]
Since $H_{q_\tau}$ is bounded and Lipschitz in $\tau$,
Lemma~\ref{lem:uniform-net} and $\inf_\tau d_\tau>0$ give
\[
 \sup_\tau\left\{
 |\hat D_\tau-d_\tau|+|\hat\theta_\tau^a-\theta_\tau|
 +\max_i|\hat\psi_i^X(\tau)-\psi_\tau^X(X_i)|
 \right\}=O_p(B_n).
\]
For the derivative terms we use
\begin{equation}\label{eq:uniform-kernel-derivative-bound}
 \sup_{b,t}\left|(\mathbb P_n-\mathbb P)
       K_h^{(j)}(t-P'b)w(X)\right|=O_p(v_n),
       \qquad\text{where }j=0,1,
\end{equation}
for $w=1$ or an entry of $P$, $c(X)$, or $Pc(X)'$, uniformly
over $b\in\mathcal B$, $t\in\mathcal J_0$, and $h\in[h_-,h_+]$.
The envelope is $O(\bar h_n^{-2})$ and the variance is
$O(\bar h_n^{-3})$ by the density bound for $P'b$.
An $n^{-4}$-net in $(b,t,h)$ has polynomial cardinality, so that
Bernstein's inequality and a union bound give the stated rate on the net.
Since $K'$ and $K''$ are bounded, the interpolation error is
$O(n^{-4}\bar h_n^{-3})=o(n^{-2})$.

Differentiating $K_h^{(j)}(t-P'b)w(X)$ in $b_r$ gives
$-K_h^{(j+1)}(t-P'b)P_rw(X)$. Since $j+1\le 2$ and $P_rw(X)$
has at most three factors, \eqref{eq:uniform-ibp} bounds the
population derivatives in $(b,t)$ uniformly in $h$. Thus \eqref{eq:uniform-coeff-bounds} and
\eqref{eq:uniform-kernel-derivative-bound} give
$\sup_{\tau,k}\|\hat A_\tau(u_k)-a_\tau(u_k)\|=O_p(B_n)$.
As in Appendix~\ref{app:cor}, the grid points where the two score
indicators differ have total weight $O_p(r_n+\Delta_n)$ uniformly
in $i$. Lemma~\ref{lem:uniform-population} and uniform
nonsingularity of $J$ then give
\[
 \max_i\sup_\tau|\hat\psi_i^\beta(\tau)-\psi_\tau^\beta(Z_i)|
   = O_p(B_n)+O_p(j_n).
\]

Write $\kappa(\tau)=\theta'(q_\tau)/f_Y(q_\tau)$ and
$\hat\kappa(\tau)=\hat B_\tau/\hat D_\tau$.
By \eqref{eq:uniform-kernel-derivative-bound} and the preceding bounds,
$\hat D_\tau\hat B_\tau=C_{h,\tau,\Delta}+O_p(B_n)$ uniformly in $\tau$.
Hence $\hat\kappa(\tau)=C_{h,\tau,\Delta}/d_\tau^2+O_p(B_n)
=\kappa(\tau)+O_p(B_n)$ by \eqref{eq:uniform-coeff-bounds}.
Also, with probability approaching one,
\[
 \sup_\tau\mathbb P_n
    |\mathbf1\{Y\le\hat q_\tau\}-\mathbf1\{Y\le q_\tau\}|
 \le \|F_n-F_Y\|_\infty+n^{-1}=O_p(n^{-1/2}).
\]
Hence the quantile term has uniform empirical $L^2$ error
$O_p(B_n+n^{-1/4})$, proving \eqref{eq:uniform-if-l2}.
Since $B_n\sqrt{\log n}=o_p(1)$ and $j_n=o_p(1)$, $e_n=o_p(1)$.
The products $\psi_s\psi_t$ form a Glivenko--Cantelli class by
boundedness and the bracketing bound in the proof of
Lemma~\ref{lem:uniform-donsker}. Covariance consistency now follows
by Cauchy--Schwarz and $\sup_\tau|\mathbb P_n\psi_\tau|=O_p(n^{-1/2})$.
\end{proof}

\begin{lemma}[Multiplier approximation]\label{lem:uniform-multiplier}
Under Assumptions~\ref{ass:uniform-model}--\ref{ass:uniform-tuning}
and~\ref{ass:uniform-inference}(i),
let $\varepsilon_1,\ldots,\varepsilon_n$ be independent standard
normal variables, independent of the data, and define
\begin{equation*}
 \hat{\mathbb G}_n^*(\tau)=\frac1{\sqrt n}\sum_{i=1}^n
     \varepsilon_i\{\hat\psi_i(\tau)-\bar{\hat\psi}_\tau\}.
\end{equation*}
Then $\hat{\mathbb G}_n^*\rightsquigarrow\mathbb G$ in
$\ell^\infty(\mathcal T)$ conditionally on the data, in probability.
This means convergence in probability in bounded-Lipschitz distance to
the Gaussian law in Theorem~\ref{thm:uniform-alr}.
\end{lemma}

\begin{proof}
Let $\mathbb G_n^\circ(\tau)=n^{-1/2}\sum_i
\varepsilon_i\{\psi_\tau(Z_i)-\mathbb P_n\psi_\tau\}$ be the oracle
multiplier process.

\bigskip\noindent
\emph{Step 1 (the Jacobian).}
Write $\tilde\psi_i$, $\tilde e_n$ and $\tilde{\mathbb G}_n^*$
for $\hat\psi_i$, $e_n$ and $\hat{\mathbb G}_n^*$ with $\hat J$
replaced by $J$. Since $\hat A_\tau$ does not involve $\hat J$,
the proof of Lemma~\ref{lem:uniform-if-plugin} with $j_n=0$ gives
\[
 A_n\equiv\sup_{\tau,k}\|\hat A_\tau(u_k)\|=O_p(1),
 \qquad
 \tilde e_n=O_p(B_n+n^{-1/4})=o_p((\log n)^{-1/2}).
\]
Uniform nonsingularity of $J$ and $j_n=o_p(1)$
give $\sup_u\|\hat J(u)^{-1}-J(u)^{-1}\|\le Cj_n$ with probability
tending to one. For $u\in\mathcal U$ and $v\in\mathbb R^d$, define
the centered score process
\[
 \mathbb S_n^*(u,v)=\frac1{\sqrt n}\sum_i\varepsilon_i
 \left[P_i\{u-\mathbf1(Y_i\le P_i'v)\}
   -\mathbb P_n\{P[u-\mathbf1(Y\le P'v)]\}\right].
\]
Centering commutes with the grid sum, so
\begin{equation}\label{eq:uniform-j-multiplier}
 \hat{\mathbb G}_n^*(\tau)-\tilde{\mathbb G}_n^*(\tau)
   =\Delta_n\sum_k\hat A_\tau(u_k)'
       \{\hat J(u_k)^{-1}-J(u_k)^{-1}\}
              \mathbb S_n^*(u_k,\hat\beta(u_k)).
\end{equation}
The coordinates $p_r(x)[u-\mathbf1\{y\le p(x)'v\}]$ form bounded
VC-type classes since the indicators are halfspaces in $(Y,P)$
\citep[Section~2.6]{VdVW1996}. Allowing a free intercept gives a
pointwise measurable enlargement. The conditional Gaussian metric
is bounded by the empirical $L^2$ metric. Thus the entropy bound
\citep[Section~2.2]{VdVW1996} gives
$\mathbb E_\varepsilon[\sup_{u,v}\|\mathbb S_n^*(u,v)\|
\mid Z_1,\ldots,Z_n]\le C$.
On the event above, \eqref{eq:uniform-j-multiplier} yields
\begin{equation}\label{eq:uniform-j-small}
 \mathbb E_\varepsilon\!\left[
 \|\hat{\mathbb G}_n^*-\tilde{\mathbb G}_n^*\|_{\mathcal T}
                    \mid Z_1,\ldots,Z_n\right]
       \le C A_nj_n=o_p(1),
\end{equation}
where $\|v\|_{\mathcal T}=\sup_{\tau\in\mathcal T}|v(\tau)|$.

\bigskip\noindent
\emph{Step 2 (the remaining terms).}
On each empirical-quantile cell $((j-1)/n,j/n]\cap\mathcal T$,
$\hat q_\tau$ is constant and centering removes
$\tau\hat B_\tau/\hat D_\tau$. Thus the centered $\tilde\psi_i$
are constant there. By the proof of Lemma~\ref{lem:uniform-donsker},
the $\psi_\tau(Z_i)$ are uniformly Lipschitz between successive
thresholds $F_Y(Y_i)$.

We add these thresholds and the cell boundaries to a regular grid
of mesh $n^{-2}$. At the $O(n^2)$ grid points and one-sided limits,
$\tilde{\mathbb G}_n^*-\mathbb G_n^\circ$ has conditional variance
at most $\tilde e_n^2$. Between adjacent points its oscillation
is at most $Cn^{-5/2}\sum_i|\varepsilon_i|$. The Gaussian maximum
inequality therefore gives
\begin{equation}\label{eq:uniform-cell-coupling}
 \mathbb E_\varepsilon\!\left[
 \|\tilde{\mathbb G}_n^*-\mathbb G_n^\circ\|_{\mathcal T}
                   \mid Z_1,\ldots,Z_n\right]
       \le C\tilde e_n\sqrt{\log n}+Cn^{-3/2}=o_p(1).
\end{equation}
The bounded Donsker class of true influence functions satisfies the
conditional multiplier central limit theorem
\citep[Section~2.9]{VdVW1996}. Empirical centering changes the
population-centered oracle process by at most
$|n^{-1/2}\sum_i\varepsilon_i|\sup_\tau|\mathbb P_n\psi_\tau|
=o_{p,\varepsilon}(1)$, so $\mathbb G_n^\circ\rightsquigarrow\mathbb G$
conditionally in probability. Equations~\eqref{eq:uniform-j-small}
and~\eqref{eq:uniform-cell-coupling}, with conditional Markov's inequality,
transfer this convergence to $\hat{\mathbb G}_n^*$.
\end{proof}

\begin{theorem}[Simultaneous confidence bands]\label{thm:uniform-bands}
Suppose Assumptions~\ref{ass:uniform-model}--\ref{ass:uniform-tuning}
and~\ref{ass:uniform-inference} hold, and use the auxiliary construction.
For $0<\alpha<1$, let $c_{1-\alpha,n}^*$ be the conditional
$(1-\alpha)$-quantile of
$T_n^*=\sup_{\tau\in\mathcal T}|\hat{\mathbb G}_n^*(\tau)/\hat\sigma(\tau)|$.
Then
\[
 \mathcal C_n(\tau)=\left[
 \hat\theta_{CF}(\tau)-\frac{c_{1-\alpha,n}^*\hat\sigma(\tau)}{\sqrt n}, \ \
 \hat\theta_{CF}(\tau)+\frac{c_{1-\alpha,n}^*\hat\sigma(\tau)}{\sqrt n}
                         \right],\qquad\text{where }\tau\in\mathcal T,
\]
satisfies
$\Pr\{\theta_\tau\in\mathcal C_n(\tau)\text{ for every }\tau\in\mathcal T\}
\to1-\alpha$. The same statement applies to the full-sample estimator
under all additional conditions of Corollary~\ref{cor:uniform-fullsample},
including its full-sample QR Bahadur representation and uniform
stochastic equicontinuity condition.
\end{theorem}

\begin{proof}
Put $\mathbb H(\tau)=\mathbb G(\tau)/\sigma(\tau)$ and
$S=\sup_{\tau\in\mathcal T}|\mathbb H(\tau)|$.
By Theorem~\ref{thm:uniform-alr},
Lemmas~\ref{lem:uniform-if-plugin} and~\ref{lem:uniform-multiplier},
and Assumption~\ref{ass:uniform-inference}(ii),
$\sqrt n(\hat\theta_{CF}-\theta_\cdot)/\hat\sigma
\rightsquigarrow\mathbb H$ in $\ell^\infty(\mathcal T)$.
The same convergence holds for $\hat{\mathbb G}_n^*/\hat\sigma$
conditionally on the data, in probability.

By Lemma~\ref{lem:uniform-donsker}, $\mathbb H$ has continuous paths
on the compact interval $\mathcal T$. It is centered Gaussian with
unit marginal variances. By \citet*[Corollary~2.1]{CCK2014},
$\E S<\infty$ and
\begin{equation}\label{eq:uniform-anti-concentration}
 \sup_{x\in\mathbb R}\Pr(|S-x|\le\varepsilon)
 \le4\varepsilon(\E S+1),\qquad\text{where }\varepsilon\ge0.
\end{equation}
Continuity of the distribution of $S$ follows from \eqref{eq:uniform-anti-concentration}. Let $\mathcal S$ be the
support of $\mathbb H$ in $C(\mathcal T)$. By symmetry and
$(\mathbb H_1+\mathbb H_2)/\sqrt 2\stackrel d=\mathbb H$ for
independent copies, $\mathcal S$ contains $0$ and $(f+g)/\sqrt 2$
whenever $f,g\in\mathcal S$. Iteration gives all dyadic linear
combinations, so $\mathcal S$ is a closed linear subspace.
Unit marginal variance implies that $\mathcal S$ contains a
nonzero function. Thus $\mathcal S$ meets every open annulus
$\{f:a<\|f\|_\infty<b\}$, $0\le a<b$.
Hence $\Pr(a<S<b)>0$.

By the continuous mapping theorem, $T_n^*$ converges conditionally
in distribution to $S$ in probability. Since the distribution of
$S$ is continuous and strictly increasing on $[0,\infty)$,
$c_{1-\alpha,n}^*$ converges in probability to the unique
$(1-\alpha)$-quantile of $S$. Slutsky's lemma gives the stated
coverage.
For the full-sample point estimator, the same argument uses
Corollary~\ref{cor:uniform-fullsample}.
\end{proof}

\paragraph{Computation.}
Use the same multipliers $\varepsilon_i$ at every $\tau$ in a replication.
The centered estimated influence functions and $\hat\sigma$ are constant
on empirical-quantile cells, so $T_n^*$ is exactly a maximum over at most
$n$ cells intersecting $\mathcal T$. Evaluate one point in each cell,
including any singleton endpoint cell. A fixed coarse collection of
quantiles calibrates only that collection; without an additional
approximation argument, it does not give the continuum statistic proved
valid here. The theorem uses the exact conditional quantile. A Monte Carlo
version has the same asymptotic coverage when the number of independent
multiplier replications tends to infinity.

\section{Examples Concerning Assumption~\ref{ass:index}}\label{sec:examples}

The following two examples illustrate when Assumption~\ref{ass:index} holds and what happens when it fails.

\begin{example}[Location-scale model]\label{ex:ls}
Let $X$ be scalar with $p(x)=(1,x)'$, and let $Y=\alpha_0+\alpha_1X+(\gamma_0+\gamma_1X)\varepsilon$, where $\varepsilon$ is independent of $X$ with distribution $F_\varepsilon$, density $f_\varepsilon$ and quantile function $Q_\varepsilon$, and $\gamma_0+\gamma_1x>0$ on the support of $X$. Then, \eqref{eq:lqr} holds with $\beta(u)=(\alpha_0+\gamma_0Q_\varepsilon(u),\ \alpha_1+\gamma_1Q_\varepsilon(u))'$. With $e(x)\equiv(q-\alpha_0-\alpha_1x)/(\gamma_0+\gamma_1x)$,
\[
\xi(x)=F_\varepsilon(e(x)),\qquad f(q\mid x)=\frac{f_\varepsilon(e(x))}{\gamma_0+\gamma_1x},\qquad\text{and}\qquad m(x)=\alpha_1+\gamma_1e(x),
\]
and Lemma~\ref{lem:id} gives
\[
\theta=\frac{\E\big[f_\varepsilon(e(X))\{\alpha_1+\gamma_1e(X)\}/(\gamma_0+\gamma_1X)\big]}{\E\big[f_\varepsilon(e(X))/(\gamma_0+\gamma_1X)\big]}.
\]
The index $I_u=\alpha_0+\gamma_0Q_\varepsilon(u)+X\{\alpha_1+\gamma_1Q_\varepsilon(u)\}$ is affine in $X$ with slope equal to the CQPE at level $u$. A direct calculation shows that Assumption~\ref{ass:index} holds, for $\epsilon$ small enough, when $X$ has a $C^2$ density that vanishes at the boundary of its support together with its first two derivatives and the matched CQPE is bounded away from zero, $\inf_x|m(x)|>0$. The localization of Assumption~\ref{ass:index} to a neighbourhood of $q$ matters here. At a level $u$ with $\alpha_1+\gamma_1Q_\varepsilon(u)=0$, the index is constant, but since $\inf_x|m(x)|>0$, this constant differs from $q$. Under a location shift ($\gamma_1=0$), the CQPE is constant, $\theta=\alpha_1$, and $\sigma^2_\tau=\Var(m(X)\mid Y=q)$ is zero. With $\gamma_1\ne0$, $\sigma^2_\tau=\gamma_1^2\Var(e(X)\mid Y=q)$. The designs of \citet{AGMM2024} are of this form, with an additional covariate in one of them and up to the unbounded support of $X$. In these designs $\gamma_0+\gamma_1X$ varies little relative to its level, so $e(X)$ varies little among the individuals with $Y=q$ and $\sigma^2_\tau$ is small. Since the additional variance of a kernel regression on observed outcomes comes from the variation of the CQPE among the individuals with outcomes near $q$, one would expect the two estimators to perform similarly in these designs, which Section~\ref{sec:mc} confirms. \tri
\end{example}

\begin{example}[Failure of index smoothness]\label{ex:fail}
Suppose first that $X$ takes finitely many values $x^{(1)},\dots,x^{(J)}$ with probabilities $\pi_1,\dots,\pi_J$, as when experience and education are recorded in whole years. Then $I_u$ has atoms, and the first expression in \eqref{eq:id} becomes
\[
\theta=\frac{\sum_j\pi_j\,m(x^{(j)})/p(x^{(j)})'\dot\beta(\xi(x^{(j)}))}{\sum_j\pi_j/p(x^{(j)})'\dot\beta(\xi(x^{(j)}))},
\]
which depends on $\dot\beta$ at the finitely many points $\xi(x^{(1)}),\dots,\xi(x^{(J)})$. The averaging that underlies Theorem~\ref{thm:main} then does not take place, and the theorem does not apply. Since $\dot\beta$ at a point can be estimated only at a nonparametric rate, the parametric rate is not to be expected in general, although it can occur in special cases, for instance when $m$ is constant, so that the weights cancel.
Suppose next, for simplicity, that $X$ is scalar and that, for some $u_0\in\U$, the map $x\mapsto p(x)'\beta(u_0)$ has a nondegenerate interior turning point whose value is $q$. If the density of $X$ is positive and continuous at that point,
the corresponding index density has an inverse square-root singularity, violating Assumption~\ref{ass:index}. Nonmonotonicity whose critical values remain away from the relevant neighborhood of $q$ need not have this consequence. Related density-estimation problems can exhibit nonstandard rates \citep{SW2009}. Similarly, a jump in a covariate density at a boundary can produce an index-density discontinuity and additional boundary terms in the derivative calculation. A further continuous covariate can restore the required index smoothness when it satisfies the conditional-density, nonvanishing-derivative, and basis-smoothness conditions described after Assumption~\ref{ass:index}. \tri
\end{example}

\section{Additional Simulation Results}\label{app:mc}

\subsection{Inference}\label{app:boot}

Table~\ref{tab:boot} reports the bootstrap experiments of Section~\ref{sec:mc}. For the proposed estimator it compares the plug-in standard error of Corollary~\ref{cor:var} with the pairs bootstrap, and for the estimator of \citet{AGMM2024} it reports the pairs bootstrap that they use.

\input{tab_boot.tex}

\subsection{Cross-Fitted and Full-Sample Estimators}\label{sec:mc-cf}

The cross-fitted estimator requires $L$ additional fits of the QR process in every replication, so the simulations report the full-sample $\hat\theta$. Table~\ref{tab:cf} compares $\hat\theta_{CF}$ ($L=5$) with $\hat\theta$ in the location-scale design and in the CPS-calibrated design. In both designs the Monte Carlo correlation between the two estimators is at least 0.997, their standard deviations differ by less than 1\%, and the coverage rates of $\hat\theta$-IF intervals differ by at most 0.004. Assumption~\ref{ass:se} thus seems innocuous in practice. 
In Table~\ref{tab:cf}, $\hat\theta_{CF}$ uses the full-sample bandwidth. In the application, the fold-specific bandwidths of the Algorithm change the cross-fitted estimates by a relative amount below $10^{-6}$.

\input{tab_cf.tex}

\subsection{Additional Results for the CPS-Calibrated Design}\label{app:mc-more}

Panel~A of Table~\ref{tab:sim} reports results for the CPS-calibrated
design of Section~\ref{sec:mc}, in which we add continuous noise to
experience and education. In Panel~B we draw $X$ directly from
the empirical distribution of the 28,155 CPS covariate vectors,
so that experience and education take integer values. We also use
the linearly interpolated and rearranged QR process from
Section~\ref{sec:app} for $Q(u\mid x)$. In this design,
Assumptions~\ref{ass:model} and~\ref{ass:index} fail and
Theorem~\ref{thm:main} does not apply (Example~\ref{ex:fail}).

\begin{table}[H]
\centering
\caption{Precision and coverage in the two CPS-calibrated designs.}\label{tab:sim}
\smallskip
\small
\setlength{\tabcolsep}{4pt}
\renewcommand{\arraystretch}{1.16}
\begin{tabular*}{\linewidth}{@{\extracolsep{\fill}}crccccccc@{}}
\toprule
 & & \multicolumn{4}{c}{Panel A. Continuous covariates}
   & \multicolumn{3}{c}{Panel B. Discrete covariates} \\
\cmidrule(lr){3-6}\cmidrule(l){7-9}
$\tau$ & $n$ & $\mathrm{sd}(\hat\theta)$ & $\mathrm{sd}(\hat\theta_{NW})$
 & Median SE & Coverage & $\sqrt n\,\mathrm{RMSE}(\hat\theta)$ & Ratio & Coverage \\
\midrule
0.1 &  2,000 & 2.430 & 2.929 & 2.401 & 0.948 & 110.60 & 1.24 & 0.949 \\
    &  5,000 & 1.521 & 1.946 & 1.529 & 0.954 & 112.29 & 1.24 & 0.952 \\
    & 28,155 & 0.667 & 0.907 & 0.647 & 0.938 & 111.79 & 1.41 & 0.947 \\
\addlinespace[3pt]
0.5 &  2,000 & 1.192 & 1.349 & 1.173 & 0.945 &  50.24 & 1.19 & 0.961 \\
    &  5,000 & 0.720 & 0.865 & 0.737 & 0.959 &  51.38 & 1.19 & 0.950 \\
    & 28,155 & 0.320 & 0.411 & 0.310 & 0.949 &  53.20 & 1.30 & 0.933 \\
\addlinespace[3pt]
0.9 &  2,000 & 0.839 & 1.110 & 0.824 & 0.949 &  38.67 & 1.34 & 0.970 \\
    &  5,000 & 0.522 & 0.725 & 0.520 & 0.950 &  40.23 & 1.43 & 0.959 \\
    & 28,155 & 0.224 & 0.347 & 0.219 & 0.949 &  41.97 & 1.61 & 0.950 \\
\bottomrule
\end{tabular*}\par
\medskip
\begin{minipage}{\linewidth}
\footnotesize
Each entry is based on 1,000 replications, except for $n=28{,}155$
in Panel~B, where we use 300. The Monte Carlo standard deviations, median
standard error of $\hat\theta$ and $\sqrt n$ times the RMSE of
$\hat\theta$ are multiplied by $10^3$. The ratio is the RMSE of
$\hat\theta_{NW}$ divided by that of $\hat\theta$. Coverage is for
the pointwise 95\% confidence intervals based on the full-sample
estimator $\hat\theta$ and the plug-in standard error of
Corollary~\ref{cor:var}.
\end{minipage}
\end{table}

At the sample size of the application, $n=28{,}155$, coverage ranges
from 93.8\% to 94.9\% in Panel~A and from 93.3\% to 95.0\% in
Panel~B. In the discrete design the RMSE of $\hat\theta_{NW}$ is
19--61\% larger than that of $\hat\theta$ across the sample sizes
and quantiles considered. In the continuous design, halving or
doubling $h$ changes the RMSE of $\hat\theta$ by at most 6\%,
with coverage between 93\% and 96\%.

\paragraph{Range of the quantile grid.}
At $\tau=0.1$ and $n=28{,}155$ in Panel~A, the bias of $\hat\theta$
is about a quarter of its Monte Carlo standard deviation. The matched
quantile level falls outside the grid for about 0.8\% of the density
mass at $q_{0.1}$, violating Assumption~\ref{ass:model}(iii).
Restricting the population calculation to the grid range raises the
UQPE by $1.7\times10^{-4}$, which accounts for the observed bias.
A finer grid over the same range does not correct this bias.
In the CPS data, the sample 0.9-quantile exceeds the fitted 0.995
conditional quantile for 2.6\% of the observations, so that the
estimate at $\tau=0.9$ may also be affected.

\end{document}

%% file: tab_main.tex
\begin{table}[tbp]\centering\small\setlength\tabcolsep{6pt}
\caption{Root mean squared errors of the proposed estimator and of the estimator of \citet{AGMM2024}.}\label{tab:main}
\begin{tabular}{@{}lrr|rr|r@{}}\toprule
 & & & \multicolumn{2}{c|}{$\sqrt n\times$RMSE} & \\
Design & $\tau$ & $n$ & Proposed & Alejo et al. & Ratio\\\midrule
Location shift & 0.25 & 500 & 1.09 & 1.10 & 1.01\\
 & 0.25 & 2,500 & 1.03 & 1.04 & 1.00\\
 & 0.25 & 5,000 & 1.09 & 1.09 & 1.00\\
 & 0.50 & 500 & 1.03 & 1.03 & 1.00\\
 & 0.50 & 2,500 & 1.00 & 1.00 & 1.00\\
 & 0.50 & 5,000 & 1.03 & 1.03 & 1.00\\
 & 0.75 & 500 & 1.07 & 1.08 & 1.01\\
 & 0.75 & 2,500 & 1.08 & 1.08 & 1.00\\
 & 0.75 & 5,000 & 1.07 & 1.08 & 1.00\\
\midrule
Location-scale & 0.25 & 500 & 13.60 & 13.79 & 1.01\\
 & 0.25 & 2,500 & 14.50 & 14.65 & 1.01\\
 & 0.25 & 5,000 & 14.56 & 14.70 & 1.01\\
 & 0.50 & 500 & 12.85 & 13.04 & 1.01\\
 & 0.50 & 2,500 & 13.15 & 13.27 & 1.01\\
 & 0.50 & 5,000 & 12.60 & 12.71 & 1.01\\
 & 0.75 & 500 & 13.15 & 13.30 & 1.01\\
 & 0.75 & 2,500 & 13.93 & 14.03 & 1.01\\
 & 0.75 & 5,000 & 13.35 & 13.43 & 1.01\\
\midrule
Heterogeneous & 0.25 & 500 & 4.18 & 4.65 & 1.11\\
 & 0.25 & 2,000 & 4.31 & 5.25 & 1.22\\
 & 0.25 & 10,000 & 4.10 & 5.56 & 1.36\\
 & 0.50 & 500 & 3.05 & 3.43 & 1.12\\
 & 0.50 & 2,000 & 3.13 & 3.84 & 1.23\\
 & 0.50 & 10,000 & 3.07 & 4.47 & 1.45\\
 & 0.75 & 500 & 2.86 & 3.45 & 1.20\\
 & 0.75 & 2,000 & 2.80 & 3.80 & 1.36\\
 & 0.75 & 10,000 & 2.84 & 4.36 & 1.53\\
\midrule
CPS-calibrated & 0.10 & 2,000 & 10.87 & 13.13 & 1.21\\
 & 0.10 & 5,000 & 10.83 & 13.77 & 1.27\\
 & 0.10 & 28,155 & 11.52 & 15.26 & 1.32\\
 & 0.50 & 2,000 & 5.35 & 6.05 & 1.13\\
 & 0.50 & 5,000 & 5.09 & 6.13 & 1.20\\
 & 0.50 & 28,155 & 5.37 & 6.91 & 1.29\\
 & 0.90 & 2,000 & 3.78 & 5.15 & 1.36\\
 & 0.90 & 5,000 & 3.71 & 5.42 & 1.46\\
 & 0.90 & 28,155 & 3.84 & 6.10 & 1.59\\
\bottomrule\end{tabular}
\par\smallskip\raggedright\footnotesize 1000 replications. Location shift and location-scale: design A1 of \citet{AGMM2024} with $\theta=0$ and $\theta=1$. Heterogeneous: $\gamma=8$. In the CPS-calibrated design, $\sqrt n\times$RMSE is multiplied by $10^2$. Ratio: RMSE of the estimator of \citet{AGMM2024} divided by that of the proposed estimator.
\end{table}

%% file: tab_cps.tex
\begin{table}[!tb]\centering\footnotesize\setlength\tabcolsep{3pt}
\caption{UQPE of potential experience on log weekly wages (CPS 1988, $n=28{,}155$).}\label{tab:cps}
\begin{tabular}{@{}l|rrrr|rr|rr|rr@{}}\toprule
 & \multicolumn{4}{c|}{Cross-fitted $\hat\theta_{CF}$} & \multicolumn{2}{c|}{Full-sample $\hat\theta$} & \multicolumn{2}{c|}{$\hat\theta_{NW}$ \citep{AGMM2024}} & \multicolumn{2}{c}{RIF-OLS}\\
$\tau$ & Estimate & SE (IF) & $h/2$ & $2h$ & Estimate & SE (boot) & Estimate & SE (boot) & Estimate & SE\\\midrule
0.1 & 2.986 & 0.073 & 2.984 & 2.985 & 2.986 & 0.072 & 3.057 & 0.098 & 2.672 & 0.095\\
0.2 & 2.949 & 0.055 & 2.949 & 2.946 & 2.950 & 0.056 & 3.003 & 0.068 & 3.037 & 0.067\\
0.3 & 2.818 & 0.044 & 2.819 & 2.813 & 2.819 & 0.043 & 2.692 & 0.059 & 3.169 & 0.053\\
0.4 & 2.639 & 0.037 & 2.640 & 2.637 & 2.640 & 0.038 & 2.559 & 0.047 & 2.969 & 0.043\\
0.5 & 2.450 & 0.033 & 2.450 & 2.448 & 2.450 & 0.031 & 2.325 & 0.042 & 2.735 & 0.037\\
0.6 & 2.261 & 0.030 & 2.261 & 2.262 & 2.261 & 0.028 & 2.130 & 0.037 & 2.408 & 0.034\\
0.7 & 2.100 & 0.028 & 2.099 & 2.103 & 2.100 & 0.026 & 2.056 & 0.033 & 2.047 & 0.031\\
0.8 & 1.916 & 0.027 & 1.915 & 1.920 & 1.915 & 0.026 & 1.923 & 0.032 & 1.821 & 0.033\\
0.9 & 1.735 & 0.029 & 1.734 & 1.740 & 1.736 & 0.028 & 1.864 & 0.035 & 1.642 & 0.042\\
\bottomrule\end{tabular}
\par\smallskip
\begin{minipage}{\textwidth}
\footnotesize
Entries $\times10^2$. QR process: convolution-smoothed QR on 199 quantile levels with smoothing bandwidth $b_n=\widehat{\mathrm{sd}}(r)\{(d+\log n)/n\}^{0.3}$. Regressors: experience, experience$^2/100$, education, and indicators for African-American, SMSA, three regions and part-time. $\hat\theta_{CF}$: $L=5$ folds, averaged over 10 random splits, $h_\ell=0.9\,\widehat{\mathrm{sd}}_{-\ell}(Y)n^{-0.3}$ computed from the training folds. The $h/2$ and $2h$ columns report $\hat\theta_{CF}$ at half and twice that bandwidth. SE (IF) is the plug-in standard error of Corollary~\ref{cor:var}. Full-sample $\hat\theta$: $h=0.9\,\widehat{\mathrm{sd}}(Y)n^{-0.3}$. $\hat\theta_{NW}$: $h=0.9\,\widehat{\mathrm{sd}}(Y)n^{-1/5}$. Bootstrap: 200 pairs bootstrap replications of the entire procedure. RIF-OLS: average derivative from the RIF regression of \citet{FFL2009}, with heteroskedasticity-robust OLS standard errors as usually reported.
\end{minipage}
\end{table}

%% file: tab_boot.tex
\begin{table}[!tb]\centering\small\setlength\tabcolsep{4pt}
\caption{Inference: median standard errors relative to the Monte Carlo standard deviation, and coverage of nominal 95\% intervals.}\label{tab:boot}
\begin{tabular}{@{}lrr|rr|rrr@{}}\toprule
 & & & \multicolumn{2}{c|}{median SE / sd} & \multicolumn{3}{c}{coverage}\\
 & & & Proposed & Alejo et al. & \multicolumn{2}{c}{Proposed} & Alejo et al.\\
Design & $\tau$ & $n$ & IF & bootstrap & IF & bootstrap & bootstrap\\\midrule
Location shift & 0.25 & 500 & 1.09 & 1.07 & 0.948 & 0.948 & 0.948\\
 & 0.5 & 500 & 1.04 & 1.03 & 0.952 & 0.948 & 0.952\\
 & 0.75 & 500 & 0.98 & 0.98 & 0.944 & 0.932 & 0.936\\
 & 0.25 & 2,000 & 1.03 & 1.02 & 0.948 & 0.948 & 0.948\\
 & 0.5 & 2,000 & 1.06 & 1.06 & 0.956 & 0.948 & 0.948\\
 & 0.75 & 2,000 & 1.06 & 1.04 & 0.956 & 0.948 & 0.952\\
\midrule
Location-scale & 0.25 & 500 & 1.03 & 0.99 & 0.932 & 0.908 & 0.916\\
 & 0.5 & 500 & 1.02 & 0.97 & 0.972 & 0.940 & 0.940\\
 & 0.75 & 500 & 1.07 & 1.02 & 0.964 & 0.944 & 0.940\\
 & 0.25 & 2,000 & 1.01 & 0.97 & 0.968 & 0.948 & 0.952\\
 & 0.5 & 2,000 & 1.01 & 0.99 & 0.956 & 0.944 & 0.944\\
 & 0.75 & 2,000 & 0.99 & 0.95 & 0.936 & 0.916 & 0.924\\
\midrule
CPS-calibrated & 0.1 & 2,000 & 1.02 & 1.02 & 0.940 & 0.945 & 0.955\\
 & 0.5 & 2,000 & 1.07 & 1.06 & 0.980 & 0.975 & 0.955\\
 & 0.9 & 2,000 & 0.98 & 1.03 & 0.940 & 0.940 & 0.950\\
 & 0.1 & 5,000 & 0.95 & 1.07 & 0.920 & 0.940 & 0.930\\
 & 0.5 & 5,000 & 0.94 & 0.89 & 0.950 & 0.950 & 0.920\\
 & 0.9 & 5,000 & 0.99 & 1.06 & 0.980 & 0.970 & 0.950\\
\bottomrule\end{tabular}
\par\smallskip\raggedright\footnotesize 250 replications in the designs of \citet{AGMM2024}, and 200 ($n=2000$) and 100 ($n=5000$) in the CPS-calibrated design. IF: plug-in standard error of Corollary~\ref{cor:var}. Bootstrap: pairs bootstrap of the whole procedure with $B=100$ draws and normal intervals. Monte Carlo standard error of a coverage rate near 0.95: about 0.014, 0.015 and 0.022 with 250, 200 and 100 replications.
\end{table}

%% file: tab_cf.tex
\begin{table}[!tb]\centering\small\setlength\tabcolsep{4.5pt}
\caption{Full-sample $\hat\theta$ versus the cross-fitted $\hat\theta_{CF}$ ($L=5$ folds, full-sample bandwidth).}\label{tab:cf}
\begin{tabular}{@{}llr|rr|rr|r|rr@{}}\toprule
 & & & \multicolumn{2}{c|}{bias} & \multicolumn{2}{c|}{sd} & & \multicolumn{2}{c}{coverage ($\hat\theta$-IF)}\\
Design & $\tau$ & $n$ & $\hat\theta$ & $\hat\theta_{CF}$ & $\hat\theta$ & $\hat\theta_{CF}$ & corr. & $\hat\theta$ & $\hat\theta_{CF}$\\\midrule
Loc.-scale & 0.25 & 1000 & 0.038 & 0.040 & 0.447 & 0.444 & 0.9997 & 0.946 & 0.950\\
Loc.-scale & 0.25 & 5000 & 0.014 & 0.015 & 0.197 & 0.196 & 0.9999 & 0.960 & 0.964\\
Loc.-scale & 0.5 & 1000 & 0.016 & 0.015 & 0.398 & 0.396 & 0.9998 & 0.952 & 0.952\\
Loc.-scale & 0.5 & 5000 & 0.007 & 0.007 & 0.191 & 0.191 & 0.9999 & 0.950 & 0.950\\
Loc.-scale & 0.75 & 1000 & -0.016 & -0.021 & 0.442 & 0.440 & 0.9997 & 0.948 & 0.948\\
Loc.-scale & 0.75 & 5000 & 0.006 & 0.004 & 0.199 & 0.198 & 0.9999 & 0.950 & 0.952\\
\midrule
CPS-cal. & 0.1 & 2000 & 0.072 & 0.079 & 2.430 & 2.425 & 0.9980 & 0.948 & 0.948\\
CPS-cal. & 0.1 & 5000 & 0.184 & 0.184 & 1.521 & 1.519 & 0.9991 & 0.954 & 0.958\\
CPS-cal. & 0.5 & 2000 & -0.101 & -0.108 & 1.192 & 1.191 & 0.9991 & 0.945 & 0.945\\
CPS-cal. & 0.5 & 5000 & -0.013 & -0.017 & 0.720 & 0.718 & 0.9995 & 0.959 & 0.959\\
CPS-cal. & 0.9 & 2000 & 0.109 & 0.128 & 0.839 & 0.837 & 0.9979 & 0.949 & 0.947\\
CPS-cal. & 0.9 & 5000 & 0.054 & 0.063 & 0.522 & 0.521 & 0.9989 & 0.950 & 0.949\\
\bottomrule\end{tabular}
\par\smallskip\raggedright\footnotesize 500 replications for the location-scale design and 1000 for the CPS-calibrated design, whose bias and sd are $\times10^3$. corr.: Monte Carlo correlation between $\hat\theta$ and $\hat\theta_{CF}$. Both intervals use the plug-in standard error of Corollary~\ref{cor:var} computed on the full sample.
\end{table}